\documentclass[11pt,a4paper]{article}
\usepackage[T1]{fontenc}
\usepackage{lmodern,amsmath,amssymb,amsthm}
\usepackage{graphicx}
\usepackage{placeins}
\usepackage[margin=27mm]{geometry}
\usepackage{microtype}
\usepackage[hidelinks]{hyperref}

\newtheorem{theorem}{Theorem}[section]
\newtheorem{proposition}[theorem]{Proposition}
\newtheorem{lemma}[theorem]{Lemma}
\newtheorem{corollary}[theorem]{Corollary} \theoremstyle{remark}
\newtheorem{remark}[theorem]{Remark} \newcommand{\E}{\mathbb E}
\newcommand{\Prob}{\mathbb P} 
\newcommand{\dd}{\,\mathrm d}
\newcommand{\doi}[1]{\href{https://doi.org/#1}{\nolinkurl{#1}}}
\allowdisplaybreaks[1] \title{Persistence rankings under two-season
variation\\ in a logistic metapopulation model} \author{Philip K.
Pollett} \date{}
\begin{document}
\maketitle
\begin{abstract}
We study how small seasonal variation in the local extinction
coefficient affects two measures of persistence in a logistic
metapopulation model with $n$ patches: the expected time to total
extinction and the asymptotic decay rate of the survival probability.
The local extinction coefficient alternates between $e-A$ and $e+A$
in seasons of equal length $\tau$, and the benchmark is the
time-independent model with coefficient $e$.
For every $n\ge2$ and all positive baseline parameters and season
lengths, sufficiently small nonzero seasonal variation increases the
extinction rate. More generally, sufficiently small simultaneous periodic perturbations
of colonisation and local extinction, with bounded zero-mean profiles,
increase the extinction rate unless the two coefficients vary in the
same proportion. In that exceptional case the extinction rate is
unchanged for every admissible amplitude.
For $2\le n\le4$ and all positive baseline parameters and season
lengths, sufficiently small variation also increases expected extinction
time from every nonzero initial state when observation begins with the
lower local extinction coefficient. The two measures thus give opposing persistence rankings.
A ten-patch counterexample, verified by exact rational arithmetic and
rigorous error bounds, shows that the direction of the expected-lifetime
response can depend on the initial occupancy. We also prove that the
extinction rate in the time-independent model is jointly convex in
colonisation and local extinction, with strict convexity along line
segments not lying on a ray through the origin. These results show why
replacing seasonal coefficients by their temporal means need not preserve
conclusions about metapopulation persistence.
\end{abstract}



\section{Introduction}

Does seasonal variation affect the persistence of a population? Even
for a particular stochastic model, the answer can depend on how
persistence is measured. We consider metapopulations: populations
occupying geographically separated habitat patches, in which local
populations may become extinct and patches may subsequently be
recolonised through dispersal.

We use two measures of persistence. The \emph{expected extinction time}
measures how long the metapopulation is expected to survive from a
specified initial occupancy and starting season, while the
\emph{asymptotic extinction rate} measures how rapidly the probability
of remaining extant decreases over long periods. As shown below, the
latter is independent of both initial occupancy and starting season.
Grimm and Wissel~\cite{GrimmWissel2004} distinguish the arithmetic mean
time to extinction from an intrinsic extinction timescale given by the
reciprocal of the long-time decay rate. In a simulation-based comparison
of viability measures, Trouillier et al.~\cite{Trouillier2023} found that
these measures generally produce similar, but not identical, rankings.
Here we establish analytically how opposing rankings can arise under
seasonal variation when the mean environmental coefficients are held fixed.

We model the number of occupied patches in a metapopulation of $n$
patches as a birth--death process in which colonisation occurs at a
logistic rate and local extinction at a linear rate. In the two-season
comparison, the colonisation coefficient $c$ is constant, while the
local extinction coefficient takes the values $e-A$ and $e+A$ in two
seasons of equal length~$\tau$; we call $A$ the \emph{seasonal
amplitude}. Replacing seasonally varying coefficients by their temporal
means is a natural simplification, but does it preserve conclusions
about persistence? We address this question by comparing the periodic
process with the time-homogeneous process having local extinction
coefficient~$e$. With $n,c,e$ and $\tau$ fixed, we determine the linear
response of expected extinction time and the quadratic response of the
asymptotic extinction rate as $A$ varies near zero.

Our first main conclusion is that for every $n\ge2$ and every
$c,e,\tau>0$, sufficiently small nonzero $A$ strictly increases the
asymptotic extinction rate. Thus small seasonal variation reduces
persistence as measured by the long-time decay rate, without any
restriction on the ratio $c/e$. The result is local in $A$ and does not
assert an ordering at arbitrary amplitudes. The result extends to
simultaneous bounded, zero-mean periodic perturbations of both
coefficients: the extinction rate increases locally unless the two
relative perturbation profiles agree almost everywhere, in which case
it is exactly unchanged.

Expected extinction time has no corresponding universal direction of
change. Suppose that observation begins at the start of the season
with the lower local extinction coefficient. For every $2\le n\le4$
and every $c,e,\tau>0$, expected extinction time initially increases
as $A$ increases from zero, from every nonzero initial state. By contrast, we give a
ten-patch counterexample, verified using exact rational arithmetic and
rigorous error bounds, in which expected extinction time initially
increases from states $1,\ldots,9$ but decreases from state $10$.
This rules out an extension of the small-system result to all $n$.
Starting instead at the beginning of the opposite season reverses
the first-order mean response.
Thus rankings can differ between persistence measures and, for expected
extinction time, between initial conditions.

The proof of the extinction-rate result has two main parts. First, we
show that the homogeneous extinction rate is strictly convex in the
local extinction coefficient for every $n\ge2$, and deduce joint
convexity in both coefficients from positive homogeneity. Strict
convexity alone, however, does not determine the seasonal response,
since the spectral terms in the coefficient of $A^2$ can have different
signs. Exploiting the logistic birth--death structure, we prove that
small sinusoidal variations in the local extinction coefficient increase
the asymptotic extinction rate, regardless of the frequency of
variation. A Fourier expansion of the periodic perturbation then allows
us to extend this result to general periodic environments, including the
two-season model.

The same transition rates also describe a finite SIS epidemic, with
upward transitions representing infection and downward transitions
representing recovery; we retain the metapopulation
interpretation throughout. Weiss and Dishon~\cite{WD} give an early
comparison of the deterministic and stochastic SIS models. They explain
how a positive endemic equilibrium in the deterministic model can
coexist with eventual extinction in every finite stochastic population,
while the mean time to extinction tends to infinity as the population
size increases.

The finite stochastic model is the patch-occupancy analogue of
Levins's deterministic differential equation for the proportion of
occupied patches~\cite{Levins}. Finite stochastic metapopulation
formulations and associated persistence questions are developed by
Etienne~\cite{Etienne2002}, Ovaskainen and Hanski~\cite{OH2003}, and
Ross and Pollett~\cite{RP}.
For every fixed finite number of patches,
absorption eventually occurs, so persistence is instead described
through quantities such as expected extinction time, quasi-stationary
behaviour and exponential decay; see, for example, van Doorn and
Pollett~\cite{vDP}. The quasi-stationary distribution and extinction
times of the homogeneous stochastic logistic model have been studied
extensively; see, in particular, the rigorous asymptotic results of
Ovaskainen~\cite{Ovaskainen2001} and the comprehensive treatment by
N\aa sell~\cite{Nasell2011}.

Seasonality can alter ecological outcomes through both its amplitude and
its timescale; White and Hastings~\cite{WH2020} give a broad discussion
of this principle. Bustamante and Robledo~\cite{BustamanteRobledo2026}
investigate the deterministic Levins model with time-dependent colonisation
and extinction coefficients, obtaining persistence and extinction criteria
in terms of upper and lower temporal averages of their difference. They
also highlight the vulnerability of deterministically persistent
metapopulations to sudden extinction during periods of low occupancy.
The present study addresses persistence in an explicitly stochastic
finite-patch setting.

Finite-state epidemic and metapopulation models with
periodically varying transition rates have been studied using Floquet
multipliers, periodic backward equations and large-population extinction
asymptotics. Baca\"er~\cite{Bacaer2015} formulates a finite-state SIS
model in a periodically varying environment, characterises its long-time
decay through the principal Floquet multiplier and derives periodic
backward equations for expected extinction time. His large-population
analysis predicts a reduction in the extinction timescale under sinusoidal
variation in transmission. Assaf, Kamenev and
Meerson~\cite{AKM2008} use large-population action approximations to
study extinction under periodic environmental forcing. Our focus is instead on the initial changes in the two persistence
measures for each fixed finite number of patches, for which a leading
large-population approximation need not determine their rankings.

The spectral and Floquet methods used below form part of a broader
theory of positive systems with periodically varying coefficients.
Calvez, Gabriel and Gaubert~\cite{CGG2014} develop general second-order
perturbation formulas for Floquet eigenvalues. The general theory
provides the relevant second-order formula but leaves open the sign of
its coefficient for the logistic chain, the question addressed here.
Clairambault, Gaubert and Perthame~\cite[Theorem~2.1]{CGP2007} compare
Floquet and Perron eigenvalues using arithmetic averages of diagonal
entries and geometric averages of off-diagonal entries. Their averaged
matrix differs from our homogeneous benchmark, which uses the arithmetic
means of the model coefficients, so their inequality does not order the
two extinction rates considered here.

The paper is organised as follows. Section~\ref{sec:framework}
introduces the model and establishes the basic results on extinction
times and long-term survival in a periodic environment.
Section~\ref{sec:response} derives the local expansions in the seasonal
amplitude and their spectral and resolvent representations.
Section~\ref{sec:twopatchranking} gives the two-patch comparison, and
Section~\ref{sec:curvature} proves strict convexity of the homogeneous
extinction rate in the local extinction coefficient and deduces joint
convexity. Section~\ref{sec:generalresolvent} establishes the general
logistic resolvent inequality and extends the rate result to
simultaneous periodic perturbations of both coefficients.
Section~\ref{sec:meanclassification} establishes the expected-lifetime
results for $n=3,4$ and gives the ten-patch counterexample. The
explicit algebraic calculations for the small-system expected-lifetime
results and the rigorous verification of the counterexample using exact
rational arithmetic are given in the appendices.

\section{Model, notation and extinction in a periodic environment}
\label{sec:framework}

We first allow both colonisation and local extinction coefficients to
vary periodically and establish the absorption and long-time survival
properties needed for the subsequent seasonal comparisons.

Let $X(t)$ be the number of occupied patches at time $t$ and suppose
that $(X(t),\, t\geq 0)$ is a time-inhomogeneous birth--death process on
$\{0,1,\ldots,n\}$, with absorbing state zero and birth and death rates
\begin{equation}
 \lambda_i(t)=c(t)i(1-i/n),\qquad \mu_i(t)=e(t)i,
\end{equation}
respectively.
An upward transition
represents colonisation of an empty patch, and a
downward transition represents extinction of the local population in
an occupied patch.
Unless more restrictive assumptions are stated, the coefficients
$c(t)$ and $e(t)$ are nonnegative, locally integrable and periodic
with common period $P>0$, the duration of one environmental cycle.

The subgenerator $K(t)=(K_{ij}(t))_{1\le i,j\le n}$ of the process has
entries
\[
K_{i,i+1}(t)=\lambda_i(t) \quad (1\le i<n),\qquad
K_{i,i-1}(t)=\mu_i(t) \quad (2\le i\le n),
\]
and
\[
K_{ii}(t)=-\bigl(\lambda_i(t)+\mu_i(t)\bigr)
\quad (1\le i\le n).
\]
We put $\lambda_n(t)=0$. All other entries are zero. Notice in particular
that
$K_{11}(t)=-(\lambda_1(t)+\mu_1(t))$, thus including the rate
of absorption from state~$1$.

Let $T_0=\inf\{t\ge 0:X(t)=0\}$ be the time of total extinction of the
metapopulation. For $0\le s\le t$, let
\[
U(s,t)=\bigl(U_{ij}(s,t)\bigr)_{1\le i,j\le n},
\qquad
U_{ij}(s,t)=\mathbb P\{X(t)=j\mid X(s)=i\}.
\]
The transition matrix satisfies the Kolmogorov \emph{forward equation}
almost everywhere in $t$:
\[
\frac{\partial}{\partial t}U(s,t)=U(s,t)K(t),
\qquad
U(s,s)=I.
\]
For a recent exposition, see~\cite{Zeifman2020}. Then
\begin{equation}
 \Prob_{s,i}(T_0>t)=(U(s,t)\boldsymbol1)_i,\qquad t\ge s.
\end{equation}
Define the expected remaining-lifetime vector
\[
 \boldsymbol u(s)=\bigl(u_i(s)\bigr)_{1\le i\le n},
 \qquad
 u_i(s)=\E_{s,i}(T_0-s).
\]
By the tail-integral formula,
\begin{equation}
 \boldsymbol u(s)=\int_s^\infty U(s,t)\boldsymbol1\dd t,
\end{equation}
where the integral may be infinite. Put
\[
 M_s=U(s,s+P),\quad
 \boldsymbol b_s=\int_s^{s+P}U(s,t)\boldsymbol1\dd t,\quad
 C_P=\int_0^P c(t)\dd t,\quad E_P=\int_0^P e(t)\dd t.
\]
Thus $M_s$ is the transition matrix over one period beginning at time
$s$, $\boldsymbol b_s$ is the vector of expected times spent before
absorption or the end of that period, and $C_P$ and $E_P$ are the
cumulative colonisation and local extinction coefficients over one
period.

Before comparing expected extinction times, we need to know that they
are finite. The period decomposition also provides a convenient way
of calculating them for different starting seasons.

\begin{proposition}\label{prop:periodicmean}
If $E_P>0$, absorption occurs almost surely from every positive state
and every starting phase, the expected absorption times are finite and
$P$-periodic, and
\begin{equation}\label{eq:periodicmean}
 \boldsymbol u(s)=(I-M_s)^{-1}\boldsymbol b_s.
\end{equation}
If $E_P=0$, absorption from a positive state is impossible.
\end{proposition}

\begin{proof}
Construct colonisation attempts at rate $nc(t)$, accepting an attempt
in state $i$ with probability $i(1-i/n)/n$. Independently, each occupied
patch has an extinction clock of rate $e(t)$.
During any period, the event that there are no colonisation attempts
and that all initially occupied patches become extinct has probability
at least
\[
 q=\exp(-nC_P)(1-\exp(-E_P))^n>0.
\]
Hence $M_s\boldsymbol1\le(1-q)\boldsymbol1$ uniformly in $s$. By
periodicity and the Chapman--Kolmogorov equations,
$U(s,s+kP)=M_s^k$, and therefore
$M_s^k\boldsymbol1\le(1-q)^k\boldsymbol1$.
Thus absorption occurs almost surely, and decomposing the integral
defining $\boldsymbol u(s)$ into successive periods gives
$\max_i u_i(s)\le P/q$.

More precisely, periodicity and the Chapman--Kolmogorov equations give
$U(s,s+kP+r)=M_s^kU(s,s+r)$ for $0\le r\le P$. Consequently,
\[
 \boldsymbol u(s)
 =\sum_{k\ge 0}M_s^k\boldsymbol b_s
 =(I-M_s)^{-1}\boldsymbol b_s,
\]
which proves \eqref{eq:periodicmean}. Since $M_{s+P}=M_s$ and
$\boldsymbol b_{s+P}=\boldsymbol b_s$, the same representation shows
that $\boldsymbol u$ is $P$-periodic.

If $E_P=0$, nonnegativity and periodicity imply that $e=0$ almost
everywhere, so the chain cannot reach zero from a positive state.
\end{proof}

The process observed at times $s,s+P,s+2P,\ldots$ is a homogeneous
discrete-time chain with transition matrix $M_s$ on the positive states.
A Perron--Frobenius argument gives the long-time exponential decay rate
and establishes its independence of the starting phase; see
\cite[Theorem~3.15]{BCG2020} for a general periodic result.

\begin{proposition}\label{prop:periodicrate}
Suppose $n\ge2$, $C_P>0$ and $E_P>0$. The matrix $M_s$ is
strictly positive. Its spectral radius $r\in(0,1)$ is independent of
$s$, and for every probability row vector $\nu$ on the positive states,
\begin{equation}\label{eq:decayrate}
 -\lim_{t\to\infty}\frac{\log(\nu U(s,t)\boldsymbol1)}{t-s}
 =\alpha,\qquad \alpha=-P^{-1}\log r.
\end{equation}
\end{proposition}

\begin{proof}
For $i<j$, consider the event that exactly $j-i$ births and no other
jumps occur during $[s,s+P]$. This event has positive probability:
each required birth rate is a positive multiple of $c(t)$, $C_P>0$,
and the total jump rate has finite integral over $[s,s+P]$.
For $i>j$, the analogous event consisting of exactly $i-j$ deaths and
no other jumps has positive probability, using $E_P>0$. For $i=j$,
the event that no jump occurs during $[s,s+P]$ has positive
probability. Hence every entry of $M_s$ is strictly positive.

Proposition~\ref{prop:periodicmean} gives
$M_s\boldsymbol1\le(1-q)\boldsymbol1$ for some $q>0$. Hence
$0<\rho(M_s)\le \lVert M_s\rVert_\infty\le 1-q<1$, where $\rho(M_s)$
denotes the spectral radius of $M_s$.

The transition matrix $U(s,t)$ is invertible, since $\det
U(s,t)=\exp\{\int_s^t\operatorname{tr}K(v)\,\dd v\}>0$. The
Chapman--Kolmogorov identity and periodicity give
\[
M_sU(s,t)=U(s,s+P)U(s+P,t+P)=U(s,t+P) =U(s,t)U(t,t+P)=U(s,t)M_t.
\]
Since
$U(s,t)$ is invertible, it follows that $M_t=U(s,t)^{-1}M_sU(s,t)$. Thus
the period matrices are similar and have the same spectral radius.
Denote their common spectral radius by~$r$.

For each $s$, choose a strictly positive right eigenvector $h_s$ and a strictly positive left eigenvector $\pi_s$ corresponding to $r$, normalised so that $\pi_s\boldsymbol1=1$ and $\pi_sh_s=1$.
Since $M_s$ is strictly positive, the Perron--Frobenius theorem implies
that $r$ is a simple eigenvalue and that every other eigenvalue has
modulus strictly less than $r$. The component of $M_s^k$ associated
with $r$ is $r^kh_s\pi_s$. Every remaining component, after division
by $r^k$, tends to zero: this remains true for a nontrivial Jordan block,
because its contribution is a polynomial in $k$ multiplied by
$(\lambda/r)^k$, where $|\lambda|<r$. Hence
\[
 r^{-k}M_s^k\to h_s\pi_s.
\]
For $t=s+kP+v$, where $0\le v<P$, periodicity and the
Chapman--Kolmogorov identity give
$U(s,t)=M_s^kU(s,s+v)$.
The matrices $U(s,s+v)$ are substochastic for all $v\geq0$.
For $0\leq v<P$, the probability of no jump during $[s,s+v]$
also gives the uniform bounds
$\delta\boldsymbol1\le U(s,s+v)\boldsymbol1\le\boldsymbol1$, where
$\delta=\exp\{-n(C_P/4+E_P)\}>0$, using $i(1-i/n)\le n/4$ and $i\le n$.

Since $\nu h_s>0$, the convergence $r^{-k}M_s^k\to h_s\pi_s$ and these uniform bounds imply
that $r^{-k}\nu U(s,t)\boldsymbol1$ is bounded above and away from zero
for all sufficiently large $k$, uniformly over $0\le v<P$. Therefore
$\log(\nu U(s,t)\boldsymbol1)=k\log r+O(1)$. Since
$k/(t-s)=k/(kP+v)\to1/P$, we obtain
\[
 -\lim_{t\to\infty}
 \frac{\log(\nu U(s,t)\boldsymbol1)}{t-s}
 =-P^{-1}\log r,
\]
which proves~\eqref{eq:decayrate}.
\end{proof}

For constant coefficients $c,e>0$, the restricted generator
is time independent; write it as $K=K(c,e)$, and let
$-\alpha_n(c,e)$ be its principal eigenvalue. The
expected-extinction-time vector is
$\boldsymbol u_0=-K^{-1}\boldsymbol1$, now with
\begin{equation}\label{eq:bdmean}
 u_{0,i}
 =\sum_{k=1}^i\sum_{j=k}^n
 \frac{\beta_k\cdots\beta_{j-1}}
 {(ek)(e(k+1))\cdots(ej)}
 =\frac1e\sum_{k=1}^i\sum_{j=k}^n
 \frac1j\left(\frac ce\right)^{j-k}
 \prod_{\ell=k}^{j-1}\left(1-\frac{\ell}{n}\right),
\end{equation}
where $\beta_k=ck(1-k/n)$.
An empty product is interpreted as one. Indeed, if
$d_k=u_{0,k}-u_{0,k-1}$, the backward equations give
$ekd_k-\beta_kd_{k+1}=1$, with $d_n=1/(en)$; backward substitution
gives the first expression in~\eqref{eq:bdmean}.

\section{Local changes under equal-length seasons}\label{sec:response}

Fix $n\ge2$ and $c,e,\tau>0$. Suppose that the first season has extinction
coefficient $e-A$ and the second $e+A$, each for duration $\tau$, so
the period of the environmental cycle is $P=2\tau$.
For signed amplitudes $A$ with $|A|<e$, put
\[
 (Dz)_i=i(z_{i-1}-z_i),\quad z_0=0,\quad
 M(A)=e^{\tau(K-AD)}e^{\tau(K+AD)}.
\]
Write $\boldsymbol u_A(0)$ for the expected absorption-time vector
at the beginning of the first season and
$\alpha(A)=-(2\tau)^{-1}\log\rho(M(A))$.

Our comparisons will be local in the seasonal amplitude. The first
nonzero terms in the expansions about the homogeneous environment will
allow us to compare the two persistence measures without solving the
periodic model separately for each amplitude.

\begin{theorem}\label{thm:localresponse}
For fixed $n,c,e,\tau$, the functions $\boldsymbol u_A(0)$ and
$\alpha(A)$ are analytic near $A=0$, and $\alpha(A)=\alpha(-A)$.
Writing $E=e^{\tau K}$ and $J_\tau=\int_0^\tau e^{tK}\dd t$,
\begin{align}
 \boldsymbol u_A(0)&=\boldsymbol u_0+A\boldsymbol v+O(A^2),
 &\boldsymbol v&=-(I+E)^{-1}J_\tau D\boldsymbol u_0,
 \label{eq:meanresponse}\\
 \alpha(A)&=\alpha_n(c,e)+b(\tau)A^2+O(A^4).
 \label{eq:rateresponse}
\end{align}
At the beginning of the other season, the coefficient of the term
linear in $A$ is $-\boldsymbol v$.
\end{theorem}

\begin{proof}
The matrix exponentials
$e^{\tau(K-AD)}$ and $e^{\tau(K+AD)}$, which govern transitions
during the two seasons, and the corresponding integrals of the survival
probabilities over each season are analytic functions of $A$.
Proposition~\ref{prop:periodicmean}
shows that $I-M(A)$ is invertible for $\lvert A\rvert<e$, and hence
that $\boldsymbol u_A(0)$ is analytic near $A=0$.

The transition matrix $M(A)$ over one complete two-season period is
strictly positive. Its spectral radius is therefore a simple eigenvalue
and, since $M(A)$ is analytic in $A$, is itself analytic near $A=0$.
Replacing $A$ by $-A$ exchanges
the two invertible factors in $M(A)$. The resulting product is similar
to $M(A)$ and therefore has the same spectral radius. Thus
$\alpha(A)=\alpha(-A)$.

Let $g$ be the $2\tau$-periodic square wave equal to $-1$ in the first
season and $+1$ in the second.
The periodic expected-extinction-time vector $\boldsymbol u_A(s)$
satisfies the backward equation almost everywhere in $s$
\[
 \boldsymbol u_A'(s)+(K+Ag(s)D)\boldsymbol u_A(s)=-\boldsymbol1,
 \qquad
 \boldsymbol u_A(s+2\tau)=\boldsymbol u_A(s).
\]
Define
\[
 \boldsymbol v(s)
 =\left.\frac{\partial}{\partial A}\boldsymbol u_A(s)\right|_{A=0}.
\]
Differentiating the backward equation with respect to $A$ at $A=0$
shows that $\boldsymbol v(s)$ is the unique $2\tau$-periodic solution
of the following equation, which holds almost everywhere in $s$:
\[
 \boldsymbol v'(s)+K\boldsymbol v(s)
 =-g(s)D\boldsymbol u_0.
\]
Since every eigenvalue of $K$ has negative real part, the unique
periodic solution is
\[
 \boldsymbol v(s)
 =\int_0^\infty e^{tK}g(s+t)D\boldsymbol u_0\,\dd t.
\]
At $s=0$, the integral over the first period is
$(E-I)J_\tau D\boldsymbol u_0$. Summing the contributions from
successive periods gives
\[
 \boldsymbol v(0)
 =(I-E^2)^{-1}(E-I)J_\tau D\boldsymbol u_0
 =-(I+E)^{-1}J_\tau D\boldsymbol u_0.
\]
The required inverses exist because every eigenvalue of $E=e^{\tau K}$
has modulus less than one. Thus the vector $\boldsymbol v$ in
\eqref{eq:meanresponse} is $\boldsymbol v(0)$, and analyticity gives
\[
 \boldsymbol u_A(0)
 =\boldsymbol u_0+A\boldsymbol v+O(A^2).
\]
Beginning at the other seasonal boundary replaces $A$ by $-A$, so the
coefficient of the term linear in $A$ is $-\boldsymbol v$.

Finally, since $\alpha(A)$ is analytic and even near $A=0$, all its odd
Taylor coefficients vanish. Therefore, on writing
$b(\tau)=\tfrac12\alpha''(0)$,
\[
 \alpha(A)=\alpha_n(c,e)+b(\tau)A^2+O(A^4),
\]
which establishes the stated expansions.
\end{proof}

The expansions define the local changes studied below. The
vector $\boldsymbol v$ is the first-order expected-extinction-time
response coefficient: its component $v_i$ is the derivative at $A=0$ of
the expected extinction time from state~$i$ at the specified seasonal
boundary. Thus $v_i>0$ means that expected extinction time initially
increases as $A$ increases from zero, whereas $v_i<0$ means that it
initially decreases. Because $\alpha(A)$ is even, its first derivative
at zero vanishes. The coefficient $b(\tau)$ is therefore the
second-order extinction-rate response coefficient: $b(\tau)>0$ means
that every sufficiently small nonzero $A$ increases the asymptotic
extinction rate.

\subsection{Spectral and resolvent representations}\label{sec:seasonalresolvent}

To determine the sign of $b(\tau)$, we express it in terms of the
relaxation modes of the homogeneous chain. This also provides a route
to treating more general periodic variation.

Define $w_1=1$ and $w_{i+1}=w_i\beta_i/[e(i+1)]$.
Then $S=\operatorname{diag}(\sqrt{w_i})$ symmetrises $K$:
\[
 H=SKS^{-1},\qquad H_{ii}=-\beta_i-ei,\qquad
 H_{i,i+1}=H_{i+1,i}=\sqrt{\beta_i e(i+1)}.
\]
The positive off-diagonal entries of the symmetric tridiagonal matrix $H$
give a simple spectrum. Choose an orthonormal eigenbasis
$u_0=u>0,u_1,\ldots,u_{n-1}$,
with $\lambda_0=-\alpha_n(c,e)>\lambda_k$ for $k\ge 1$, and put
\[
 \gamma_k=\lambda_0-\lambda_k,\qquad T=SDS^{-1},\qquad
 a_k=-\frac{(u^{\mathsf T}Tu_k)(u_k^{\mathsf T}Tu)}{\gamma_k}.
\]
Here $S$ is evaluated at the baseline and held fixed during amplitude
perturbation. Define
\[
 \mathcal F(s)=\sum_{k=1}^{n-1}\frac{a_k\gamma_k^2}{\gamma_k^2+s},
 \qquad s\ge 0.
\]
The weights $a_k$ need not be nonnegative.

\paragraph{Floquet perturbation.}
Our next result specialises the second-variation mechanism of Calvez,
Gabriel and Gaubert~\cite[Proposition~10]{CGG2014} to the logistic chain
with square-wave forcing. Their equation~(15) uses scalar periodic
relaxation equations for the nonprincipal modes, and the display
immediately preceding equation~(17) gives the sinusoidal response.
Our baseline spectrum is real and simple by symmetrisation. We do not
require a stationary point of the homogeneous principal eigenvalue:
the zero-mean forcing makes the first-order Floquet response vanish,
and the proof below accounts explicitly for the principal-mode component.

Their exponent is a growth exponent, whereas ours is its negative,
so $\lambda_F(A)=-\alpha(A)$ and $\lambda_F''(0)=-2b(\tau)$.
Our Fourier formula sums the single-frequency responses over the odd
harmonics of the square wave; the hyperbolic-tangent formula evaluates
the response for the two constant seasons. The subsequent sign proofs
rely on the logistic birth--death structure, not on the general
second-variation formula alone.

\begin{proposition}\label{prop:seasonalresolvent}
For every $\tau>0$,
\begin{align}
 b(\tau)&=\sum_{k=1}^{n-1}a_k
 \left[1-\frac{\tanh(\tau\gamma_k/2)}{\tau\gamma_k/2}\right],
 \label{eq:seasonalspectral}\\
 b(\tau)&=\sum_{m=0}^{\infty}
 \frac{8}{(2m+1)^2\pi^2}
 \mathcal F\!\left(\frac{(2m+1)^2\pi^2}{\tau^2}\right).
 \label{eq:seasonalresolvent}
\end{align}
Moreover,
\[
 \sum_{k=1}^{n-1}a_k=\frac12\alpha''(e).
\]
If $\mathcal F(s)>0$ for every $s>0$, then $b(\tau)>0$ for every
$\tau>0$.
\end{proposition}
\begin{proof}
Let $g$ be the $2\tau$-periodic square wave taking the values $-1$
and $+1$ in the first and second seasons. In the fixed symmetric
coordinates the generator is $H+Ag(t)T$. The positive periodic left
Floquet profile $p_A$ satisfies, almost everywhere in $t$,
\[
 p_A'=p_A(H+AgT)+\alpha(A)p_A.
\]
The principal eigenvalue of the period matrix is simple, so a
suitably normalised left eigenvector can be chosen analytically in $A$
near zero. Evolving this vector under the analytic fundamental matrix
and multiplying by $e^{\alpha(A)t}$ gives an analytic periodic profile
$p_A$. At amplitude zero take $p_0=u^{\mathsf T}$. Write the first-order
profile as $\sum_k y_k(t)u_k^{\mathsf T}$. The component equations
below hold almost everywhere in $t$. For $k\ge 1$,
\[
 y_k'+\gamma_k y_k=g(t)u^{\mathsf T}Tu_k.
\]
For the principal component, $y_0'=g(t)u^{\mathsf T}Tu$.
It follows that $\langle gy_0\rangle=0$: if
$u^{\mathsf T}Tu\ne0$, integrate the derivative of $y_0^2$ over
a period, and otherwise $y_0$ is constant and $\langle g\rangle=0$.
Averaging the second-order principal-component equation gives
\[
 b(\tau)=-\sum_{k=1}^{n-1}
       (u_k^{\mathsf T}Tu)\langle gy_k\rangle.
\]
The paired squared Fourier coefficients of $g$ at the positive
frequencies $\Omega_m=(2m+1)\pi/\tau$ are
$w_m=8/[(2m+1)^2\pi^2]$. Parseval's identity and the scalar periodic
resolvent therefore give
\[
 \langle gy_k\rangle=(u^{\mathsf T}Tu_k)
       \sum_{m=0}^{\infty}w_m
       \frac{\gamma_k}{\gamma_k^2+\Omega_m^2}.
\]
This proves~\eqref{eq:seasonalresolvent}. The series is absolutely
convergent. Equivalently, direct solution over the two constant
seasons gives
\[
 \langle gy_k\rangle=
 \frac{u^{\mathsf T}Tu_k}{\gamma_k}
 \left[1-\frac{\tanh(\tau\gamma_k/2)}{\tau\gamma_k/2}\right],
\]
which proves~\eqref{eq:seasonalspectral}.
For the homogeneous perturbation $K(e+A)=K+AD$, ordinary simple
 eigenvalue perturbation in these fixed coordinates gives
$\alpha''(e)/2=\sum_k a_k$. The final assertion
follows from the positive weights in~\eqref{eq:seasonalresolvent}.
\end{proof}

\section{An exact local ranking reversal}
\label{sec:twopatchranking}
Take $n=2$, write $q=c/2>0$, and let $e>0$ be the baseline
local extinction coefficient. Each season has length $\tau>0$, so $P=2\tau$.
As before, observation begins with the lower local extinction
coefficient, $e-A$, followed by $e+A$, with $0<A<e$.
For signed $A$ near zero, write
\[
 K(x)=\begin{pmatrix}-q-x&q\\2x&-2x\end{pmatrix},\qquad
 D=\begin{pmatrix}-1&0\\2&-2\end{pmatrix},\qquad
 M(A)=e^{\tau K(e-A)}e^{\tau K(e+A)}.
\]
Let $\boldsymbol u_A(0)$ denote the mean lifetime vector at this
starting season and set
\[
 \alpha(A)=-(2\tau)^{-1}\log\rho(M(A)).
\]
Define
\[
 d=\frac12\sqrt{q^2+6qe+e^2},\qquad
 \boldsymbol u_0=\begin{pmatrix}e^{-1}+q/(2e^2)\\3/(2e)+q/(2e^2)\end{pmatrix}.
\]
The next theorem compares the seasonal environment with its homogeneous
benchmark at the same mean local extinction coefficient.

\begin{theorem}
For each fixed $q,e,\tau>0$, there exists $A_*\in(0,e)$ such that
\[
 u_{A,i}(0)>u_{0,i}\quad(i=1,2),\qquad
 \alpha(A)>\alpha(0),\qquad 0<A<A_*.
\]
Moreover,
\begin{equation}\label{eq:twopatchalphacoefficient}
 \alpha(A)=\frac{q+3e}{2}-d+bA^2+O(A^4),\qquad
 b=\frac{q^2}{4d^4}\left(d-\frac{\tanh(\tau d)}{\tau}\right)>0.
\end{equation}
Writing $L=-K(e)$, $\boldsymbol z=-D\boldsymbol u_0$, and
$f(x)=\tanh(\tau x/2)/x$, the mean expansion is
\[
 \boldsymbol u_A(0)=\boldsymbol u_0+A\boldsymbol v+O(A^2),
 \qquad \boldsymbol v=f(L)\boldsymbol z>\boldsymbol0.
\]
\end{theorem}
\begin{proof}
Put $B(x)=K(x)+(q+3x)I/2$ and
$d_\pm=\tfrac12\sqrt{q^2+6q(e\pm A)+(e\pm A)^2}$.
Direct multiplication gives
\[
 B(x)^2=d(x)^2I,\qquad
 \frac12\operatorname{tr}\bigl(B(e-A)B(e+A)\bigr)=d^2-A^2/4.
\]
Consequently $M(A)=e^{-\tau(q+3e)}N(A)$, where
$N(A)=e^{\tau B(e-A)}e^{\tau B(e+A)}$ has determinant one.
Using
\[
 e^{\tau B(x)}=\cosh(\tau d(x))I+
       \frac{\sinh(\tau d(x))}{d(x)}B(x),\qquad
 d(x)=\tfrac12\sqrt{q^2+6qx+x^2},
\]
we obtain the exact half-trace
\[
 C(A):=\tfrac12\operatorname{tr}N(A)
 =\cosh(\tau d_-)\cosh(\tau d_+)
 +\frac{d^2-A^2/4}{d_-d_+}
       \sinh(\tau d_-)\sinh(\tau d_+).
\]
At zero, $C(0)=\cosh(2\tau d)>1$. A determinant-one two-by-two
matrix with half-trace $C>1$ has eigenvalues
$e^{\pm\operatorname{arcosh}C}$. Hence the real branch
$z(A)=\operatorname{arcosh}C(A)$ is analytic near zero, and the larger
eigenvalue of $N(A)$ is $e^{z(A)}$. It is the Perron eigenvalue because
$N(A)$ is strictly positive for $|A|<e$. Therefore
\[
 \alpha(A)=\frac{q+3e}{2}-\frac{z(A)}{2\tau}.
\]
By Theorem~\ref{thm:localresponse}, $\alpha$ is even near zero.

For clarity, the intermediate expansion is
\[
 d_\pm=d\pm\frac{3q+e}{4d}A-\frac{q^2}{4d^3}A^2+O(A^3),
 \qquad
 \frac{d^2-A^2/4}{d_-d_+}=1+\frac{q^2}{d^4}A^2+O(A^4).
\]
It follows that $C(A)=\cosh(2\tau d)+C_2A^2+O(A^4)$, where
\[
 C_2=-\frac{\tau q^2}{2d^3}\sinh(2\tau d)
       +\frac{q^2}{d^4}\sinh^2(\tau d).
\]
Dividing this coefficient by $\sinh(2\tau d)$ gives
\[
 z(A)=2\tau d+\frac{q^2}{2d^4}
       \bigl(\tanh(\tau d)-\tau d\bigr)A^2+O(A^4).
\]
This proves \eqref{eq:twopatchalphacoefficient}; its strict sign follows
from $\tanh x<x$ for $x>0$.

For the mean, the first-order response in
Theorem~\ref{thm:localresponse} gives, on writing $E=e^{\tau K(e)}$,
\[
 \boldsymbol v=-(I+E)^{-1}
       \left(\int_0^\tau e^{tK(e)}\dd t\right)D\boldsymbol u_0
       =f(L)\boldsymbol z,
 \qquad
 \boldsymbol z=\begin{pmatrix}(e+q/2)/e^2\\1/e\end{pmatrix}>\boldsymbol0.
\]
The eigenvalues of $L$ are $\lambda_\pm=(q+3e)/2\pm d$.
They are distinct and positive, since
$(q+3e)^2-4d^2=8e^2>0$.
The function $f$ is positive and strictly decreasing on $(0,\infty)$:
its derivative has the sign of
$y\operatorname{sech}^2y-\tanh y$, where $y=\tau x/2$.
The negative of this expression vanishes at zero and has derivative
$2y\operatorname{sech}^2y\tanh y>0$ for $y>0$.

Interpolation at the two distinct eigenvalues gives
\[
 f(L)=f(\lambda_-)I+
 \frac{f(\lambda_+)-f(\lambda_-)}{\lambda_+-\lambda_-}
       (L-\lambda_-I).
\]
The divided difference is negative and the off-diagonal entries of $L$
are negative, so the off-diagonal entries of $f(L)$ are positive.
For the diagonal entries, write $L_{11}=q+e$ and $L_{22}=2e$.
The identity
\[
 (\lambda_+-\lambda_-)^2
 =(L_{11}-L_{22})^2+8qe
\]
shows that both diagonal entries lie strictly between $\lambda_-$
and $\lambda_+$. Each diagonal entry of $f(L)$ is therefore a convex
combination of $f(\lambda_-)$ and $f(\lambda_+)$, and is positive.
Thus $f(L)$ is entrywise positive and $\boldsymbol v>\boldsymbol0$.
The expansions, with their strictly positive leading coefficients,
now give a common $A_*\in(0,e)$ for both mean comparisons and the
extinction-rate comparison.
\end{proof}

\paragraph{Limiting checks.}
For fixed $q,e>0$, the quadratic extinction-rate coefficient satisfies
\[
 b=\frac{q^2}{12d}\tau^2+O(\tau^4)\quad(\tau\downarrow0),
 \qquad b\to \frac{q^2}{4d^3}\quad(\tau\to\infty).
\]
The latter agrees with the quadratic coefficient of the average of the
two homogeneous extinction rates. Similarly,
\[
 \boldsymbol v\sim\frac\tau2\boldsymbol z\quad(\tau\downarrow0),
 \qquad \boldsymbol v\to L^{-1}\boldsymbol z
       \quad(\tau\to\infty),
\]
where the vector asymptotic is componentwise. The long-season mean
limit agrees with the homogeneous response to reducing the local extinction coefficient.
These are limits of the response coefficients, not claims that the
small-amplitude remainders are uniform in $\tau$.

\begin{figure}[htbp]
\centering
\includegraphics[width=0.98\textwidth]{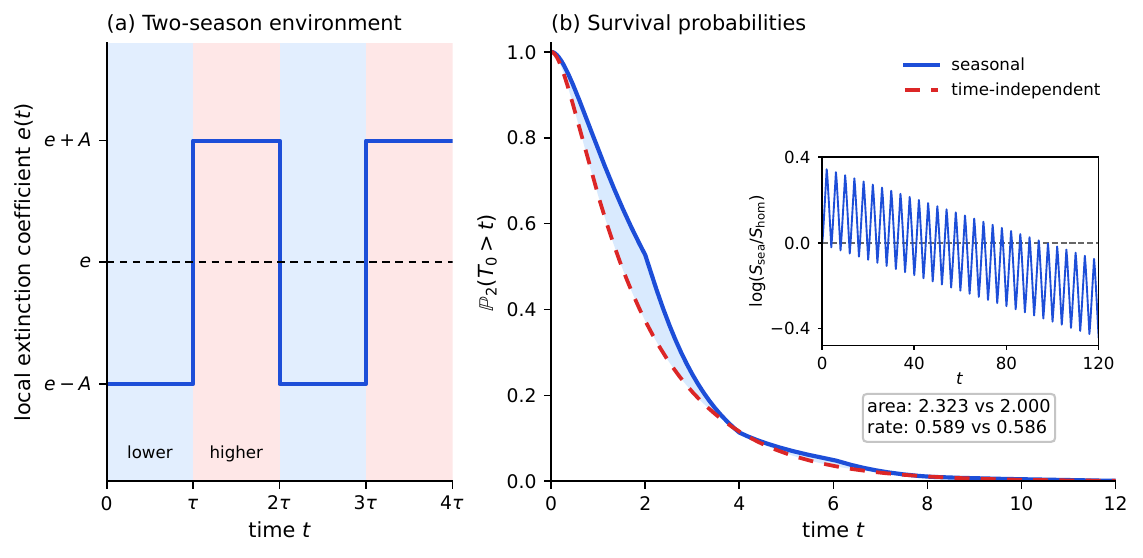}
\caption{Illustration of the opposing persistence rankings in the two-patch
model, with $c=2$, $e=1$, $A=0.25$ and season length
$\tau=2$, starting from both patches
occupied at the beginning of the season with the lower local extinction
coefficient. Panel~(a) shows the alternating coefficient $e(t)$, equal
to $e-A$ and $e+A$ in successive seasons. Panel~(b) compares the
seasonal survival probability $S_{\rm sea}$ (solid curve) with that of the
time-homogeneous model $S_{\rm hom}$ having coefficient $e$ (dashed curve).
The inset shows $\log(S_{\rm sea}/S_{\rm hom})$ over a longer time interval;
its sign indicates which survival probability is greater. The areas under
the full survival curves, equal to the expected extinction times, are
$2.323$ and $2.000$, whereas the asymptotic extinction rates are $0.589$
and $0.586$, respectively. Thus seasonality increases the expected
extinction time but also increases the long-time extinction rate.}
\label{fig:seasonalresponse}
\end{figure}

\paragraph{Illustration.}
Figure~\ref{fig:seasonalresponse} illustrates these opposing rankings.
Writing $S_{\rm sea}(t)$ and $S_{\rm hom}(t)$ for the seasonal and
homogeneous survival probabilities, respectively, the inset shows
oscillations in their log ratio together with a downward long-time trend.
By the extinction-rate characterisation,
\[
 \lim_{t\to\infty}\frac1t\log\frac{S_{\rm sea}(t)}{S_{\rm hom}(t)}
 =-(\alpha_{\rm sea}-\alpha_{\rm hom})<0.
\]

% ACCESSIBILITY TEXT FOR FIGURE 1
% Two-panel figure for the two-patch model. Panel (a) shows the local
% extinction coefficient alternating between e-A and e+A, each season
% lasting tau, with mean e. Panel (b) compares survival probabilities
% in the seasonal environment (solid curve) and the time-independent
% environment (dashed curve), starting with both patches occupied.
% The seasonal model has a longer expected extinction time (2.323
% versus 2.000), given by the area under the full survival curve,
% but a larger asymptotic extinction rate (0.589 versus 0.586).
% The inset shows the logarithm of the ratio of the seasonal to the
% time-independent survival probability. This oscillates with a
% downward trend, remaining negative towards the end of the interval
% shown, indicating lower survival probabilities in the seasonal
% environment at these later times.

\section{Strict convexity of the homogeneous extinction rate}\label{sec:curvature}
\subsection{Shape of the principal eigenfunction}
\label{subsec:thresholdcrossingintegrated}

The extinction-rate coefficient has a long-season limit determined by
the curvature of the homogeneous extinction rate. We first establish
the shape properties needed to prove that this curvature is strictly
positive for every number of patches. Variational representations and
computable bounds for the decay parameter of birth--death processes
have been developed by Sirl, Zhang and Pollett~\cite{SZP2007} and
van Doorn~\cite{vanDoorn2015}. Our concern here is the curvature of
this parameter as a function of the model coefficients for the
stochastic logistic chain.

Fix $n\ge2$ and $c,e>0$. Let $K$ be the transient row-generator
with birth rates $\beta_i=ci(1-i/n)$ and death rates $ei$.
Write $K\boldsymbol h=-\alpha\boldsymbol h$, with
$\boldsymbol h>\boldsymbol0$ and $\alpha>0$, and set $h_0=0$.

The principal eigenfunction describes the dependence of the leading
long-time survival term on initial occupancy. We first show that it
increases with occupancy, but that its successive increments decrease.
This shape property will be used to control the terms in the curvature
formula.

\begin{lemma}\label{lem:perronshapeintegrated}
$h_1-h_0>h_2-h_1>\cdots>h_n-h_{n-1}>0$.
\end{lemma}
\begin{proof}
Put $\boldsymbol f(t)=\exp(tK)\boldsymbol1$ and $f_0(t)=0$.
For $1\le i\le n$, let $d_i(t)=f_i(t)-f_{i-1}(t)$.
Taking first differences of $\boldsymbol f'=K\boldsymbol f$ gives
\[
 d_i'=\beta_i d_{i+1}-(\beta_{i-1}+ei)d_i
       +e(i-1)d_{i-1},
\]
where $\beta_0=\beta_n=0$ and terms with zero boundary coefficients
are omitted. This linear system has nonnegative off-diagonal entries
and initial vector $(1,0,\ldots,0)$, so $d_i(t)\ge 0$.
For $1\le i<n$, put $r_i(t)=d_i(t)-d_{i+1}(t)$.
Since $2\beta_i-\beta_{i-1}-\beta_{i+1}=2c/n$, subtraction gives
\[
 r_i'=\frac{2c}{n}d_{i+1}+e(i-1)r_{i-1}
       -\{\beta_{i-1}+e(i+1)\}r_i+\beta_{i+1}r_{i+1}.
\]
Again the off-diagonal coefficients and forcing are nonnegative,
and $\boldsymbol r(0)=(1,0,\ldots,0)$, so $r_i(t)\ge 0$.
The Perron limit of $\exp(\alpha t)\boldsymbol f(t)$ is a positive
multiple of $\boldsymbol h$. Thus, writing
$\delta_i=h_i-h_{i-1}$, we obtain
$\delta_i\ge 0$ and $\delta_i-\delta_{i+1}\ge 0$.
The first-difference matrix is an irreducible Metzler matrix similar to $K$,
so its nonzero nonnegative eigenvector $\boldsymbol\delta$ is
strictly positive. If $\epsilon_i=\delta_i-\delta_{i+1}$ were zero,
its eigenvector equation, obtained from the second-difference system,
would have zero left-hand side and strictly positive right-hand side:
the forcing $(2c/n)\delta_{i+1}$ is positive and all neighbouring
$\epsilon$ terms are nonnegative. Hence $\epsilon_i>0$ for every $i<n$.
\end{proof}

Retain the notation of Lemma~\ref{lem:perronshapeintegrated}, which gives
\[
 \delta_1>\delta_2>\cdots>\delta_n>0,
 \qquad \delta_i=h_i-h_{i-1}.
\]
Define
\[
 \eta_i=\frac{i\delta_i}{h_i},\qquad 1\le i\le n.
\]

For the curvature calculation we need to control not only these
increments but also their normalised values $\eta_i$. These quantities
express the effect of the extinction part of the generator on the
principal eigenfunction, since $(Dh)_i=-h_i\eta_i$. Their monotonicity
will give a strict sign for the weighted partial sums used below.

\begin{lemma}\label{lem:thresholdcrossingintegrated}
$\eta_1\ge\eta_2\ge\cdots\ge\eta_n$.
\end{lemma}

\begin{proof}
Since $h_i=\sum_{j=1}^i\delta_j\ge i\delta_i$, we have
$0<\eta_i\le 1$ and $\eta_1=1$.
The eigenvector equations give
\[
 \beta_i\delta_{i+1}-ei\delta_i=-\alpha h_i
 \qquad(1\le i<n),
 \qquad en\delta_n=\alpha h_n.
\]
Consequently,
\[
 \eta_n=\frac{\alpha}{e},\qquad
 e\eta_i-\alpha=\frac{\beta_i\delta_{i+1}}{h_i}>0
 \quad(1\le i<n).
\]
In particular, $0<\alpha/e<1$.
Using $h_{i+1}=h_i+\delta_{i+1}$, we obtain
\[
 \eta_{i+1}=\Phi_i(\eta_i),\qquad
 \Phi_i(s)=\frac{(i+1)(es-\alpha)}{\beta_i+es-\alpha}
 \quad(1\le i<n).
\]
For $s>\alpha/e$, the denominator satisfies
$\beta_i+es-\alpha>\beta_i>0$, and
\[
 \Phi_i'(s)=\frac{(i+1)e\beta_i}
 {(\beta_i+es-\alpha)^2}>0.
\]
Thus every $\Phi_i$ is strictly increasing on this common interval.

Suppose that $\eta_j<\eta_{j+1}$ for some $j$.
Choose $\theta\in(\eta_j,\eta_{j+1})$ distinct from every
$\eta_\ell$. Then $\alpha/e<\theta<1$.
Because $\eta_1>\theta>\eta_j$, there is a down-crossing at an
edge $i<j$:
\[
 \eta_i>\theta>\eta_{i+1}.
\]
Likewise, because $\eta_{j+1}>\theta>\eta_n$, there is a
down-crossing at an edge $k>j$:
\[
 \eta_k>\theta>\eta_{k+1}.
\]
The edge $j$ is an up-crossing, so $i<j<k$, with all three
indices in $\{1,\ldots,n-1\}$.

Put
\[
 \kappa_\theta=e-\frac{\alpha}{\theta}>0,
 \qquad
 B_\theta(x)=cx(1-x/n)-\kappa_\theta(x+1-\theta).
\]
For every edge $\ell$,
\[
 \Phi_\ell(\theta)-\theta
 =-\frac{\theta B_\theta(\ell)}
 {\beta_\ell+e\theta-\alpha},
\]
whose denominator is positive.
At a down-crossing, strict increase of $\Phi_\ell$ gives
\[
 \Phi_\ell(\theta)<\Phi_\ell(\eta_\ell)
 =\eta_{\ell+1}<\theta,
\]
so $B_\theta(\ell)>0$.
At the up-crossing $j$, it gives
\[
 \Phi_j(\theta)>\Phi_j(\eta_j)=\eta_{j+1}>\theta,
\]
so $B_\theta(j)<0$.
We therefore have
$B_\theta(i)>0$, $B_\theta(j)<0$, and $B_\theta(k)>0$.
But $B_\theta''(x)=-2c/n<0$, and concavity implies
\[
 B_\theta(j)\ge
 \frac{k-j}{k-i}B_\theta(i)
 +\frac{j-i}{k-i}B_\theta(k)>0,
\]
a contradiction. Hence no adjacent increase is possible.
\end{proof}

\begin{remark}
Strict monotonicity is not needed here; it is established later in
Lemma~\ref{lem:logisticcommutator}.
For the subsequent edge argument, let $m_i>0$ with
$\sum_{i=1}^n m_i=1$, and put
$\bar\eta=\sum_{i=1}^n m_i\eta_i$.
Then, for every $1\le i<n$,
\[
 \sum_{j=1}^i m_j(\eta_j-\bar\eta)
 =\sum_{j\le i}\sum_{k>i}m_jm_k(\eta_j-\eta_k)>0.
\]
Indeed, all terms are nonnegative and the term $(j,k)=(1,n)$
is strictly positive because $\eta_1=1>\alpha/e=\eta_n$.

\end{remark}

\subsection{Edge bounds and strict homogeneous convexity}
\label{subsec:edgeconvexitycomplete}

Continue with the homogeneous logistic generator and notation of
Section~\ref{subsec:thresholdcrossingintegrated}, keeping $n\ge2$
and $c>0$ fixed when differentiating with respect to $e>0$.
Write $\alpha=\alpha_n(c,e)$ and choose positive Perron vectors with
\[
 K\boldsymbol h=-\alpha\boldsymbol h,\qquad
 \boldsymbol\pi K=-\alpha\boldsymbol\pi,\qquad
 \boldsymbol\pi\boldsymbol h=1.
\]
Define
\begin{align*}
 m_i&=\pi_i h_i, &
 C_i&=\pi_i\beta_i h_{i+1}\quad(1\le i<n),\\
 v_i&=\beta_i-ei, &
 \bar v&=\sum_{j=1}^n m_jv_j, &
 F_i&=\sum_{j=1}^i m_j(v_j-\bar v).
\end{align*}
Thus $m_i>0$, $\sum_i m_i=1$ and $C_i>0$.
The law $\boldsymbol m$ is the invariant law of the conditioned chain,
not the quasi-stationary law obtained by normalising $\boldsymbol\pi$
to sum to one. Set $C_0=C_n=0$.
Retain $\eta_i=i(h_i-h_{i-1})/h_i$, and put
\[
 \bar\eta=\sum_{j=1}^n m_j\eta_j,\qquad
 G_i=\sum_{j=1}^i m_j(\eta_j-\bar\eta).
\]

The curvature calculation will involve the centred drift sums $F_i$
and the edge weights $C_i$. The following identities relate these
quantities to the partial sums of the centred normalised increments,
whose sign we have just established.

\begin{lemma}\label{lem:edgeprefixcomplete}
$\bar v=\alpha-2e\bar\eta$, $F_i=C_i-2eG_i$ $(1\le i<n)$.
\end{lemma}
\begin{proof}
Reversibility of the birth--death generator gives
\[
 C_{j-1}=\pi_j e j h_{j-1},\qquad
 e m_j\eta_j=e j m_j-C_{j-1}.
\]
At $j=1$, these formulas use $h_0=0$ and $C_0=0$;
they do not discard the absorption term in~$K$.
Multiplying the $j$th right-eigenvector equation by $\pi_j$ gives
\[
 C_{j-1}+C_j=m_j(\beta_j+e j-\alpha).
\]
Consequently,
\[
 m_jv_j=C_j-C_{j-1}+\alpha m_j-2e m_j\eta_j.
\]
Summing over all states proves the first identity. Summing over
$j\le i$ and subtracting $\bar v\sum_{j\le i}m_j$ proves the second.
\end{proof}

The second identity gives the upper bound on $F_i$ directly from
$G_i>0$. A lower bound is also needed: together the two bounds ensure
that each edge contributes positively to the curvature.

\begin{proposition}\label{prop:strictedgeboundscomplete}
$0<F_i<C_i$ $(1\le i<n)$.
\end{proposition}
\begin{proof}
By Lemma~\ref{lem:thresholdcrossingintegrated}, $\eta_i$ is
nonincreasing, with $\eta_1=1>\alpha/e=\eta_n$.
The weighted-prefix identity in the subsequent remark gives $G_i>0$
for every proper split. Lemma~\ref{lem:edgeprefixcomplete} therefore
gives $F_i<C_i$.

For the lower bound, $\eta_j\ge\alpha/e$ for all $j$, with strict
inequality at $j=1$, so $\bar\eta>\alpha/e$ and
\[
 \bar v=\alpha-2e\bar\eta<-\alpha.
\]
Lemma~\ref{lem:perronshapeintegrated} and the first eigenvector row give
\[
 \alpha=e-\beta_1\frac{h_2-h_1}{h_1}>e-\beta_1,
 \qquad v_1=\beta_1-e>-\alpha>\bar v.
\]
Also $v_n=-en$ is the strict minimum of $v_j$, since
\[
 v_j-v_n=\beta_j+e(n-j)>0\qquad(j<n).
\]
Hence $v_n<\bar v$.
The sequence $v_i=ci(1-i/n)-ei$ is concave. Its superlevel set above
$\bar v$ is therefore an initial interval containing state $1$ and
excluding state $n$. Thus $v_i-\bar v$ has a positive initial part
and a negative terminal part, allowing zeros between them.
Its total weighted sum is zero. Before the sign change, each proper
prefix contains the strictly positive state-$1$ term and no negative
terms. After the sign change, that prefix equals minus a tail containing
the strictly negative state-$n$ term and no positive terms.
Every proper weighted prefix is therefore strictly positive, proving
$F_i>0$.
\end{proof}

We can now turn to the curvature itself. The following expression
reduces its sign to the edge bounds above and establishes strict
convexity without any restriction on the baseline ratio $c/e$.

\begin{theorem}\label{thm:homogeneousconvexitycomplete}
For every $n\ge2$ and $c,e>0$,
\begin{equation}\label{eq:edgecurvaturecomplete}
 \frac{\partial^2\alpha_n}{\partial e^2}(c,e)
 =\frac{1}{2e^2}\sum_{i=1}^{n-1}
   \left(C_i-\frac{F_i^2}{C_i}\right)>0.
\end{equation}
\end{theorem}
\begin{proof}
Define $w_1=1$ and $w_{i+1}=w_i\beta_i/[e(i+1)]$.
Let $S=\operatorname{diag}(\sqrt{w_i})$ and $H=SKS^{-1}$.
Then $H$ is symmetric, with entries
\[
 H_{ii}=-\beta_i-ei,\qquad
 H_{i,i+1}=H_{i+1,i}=\sqrt{\beta_i e(i+1)}.
\]
Its dominant eigenvalue $\lambda_0=-\alpha$ is simple and locally
analytic in $e>0$. Choose a positive unit eigenvector $\boldsymbol u$
and an orthonormal eigenbasis $\boldsymbol u_0=\boldsymbol u,
\boldsymbol u_1,\ldots,\boldsymbol u_{n-1}$, with
$\gamma_k=\lambda_0-\lambda_k>0$ for $k\ge 1$.
The Perron vectors may be chosen as
$\boldsymbol h=S^{-1}\boldsymbol u$ and
$\boldsymbol\pi=\boldsymbol u^{\mathsf T}S$, without changing
$\boldsymbol m$ or the $C_i$. Thus
\[
 m_i=u_i^2,\qquad C_i=u_iH_{i,i+1}u_{i+1}.
\]
Put $V=\operatorname{diag}(v_i)$ and let $H_{\mathrm{off}}$ denote
the off-diagonal part of $H$. Differentiating the displayed entries,
including their dependence on $e$, gives
\[
 H'=\frac{H+V}{2e},\qquad H''=-\frac{H_{\mathrm{off}}}{4e^2}.
\]
Differentiation of $H\boldsymbol u=\lambda_0\boldsymbol u$ with
$\boldsymbol u^{\mathsf T}\boldsymbol u=1$ gives
\[
 \lambda_0''=\boldsymbol u^{\mathsf T}H''\boldsymbol u
 +2\sum_{k=1}^{n-1}
 \frac{(\boldsymbol u_k^{\mathsf T}H'\boldsymbol u)^2}{\gamma_k}.
\]
Since $\boldsymbol u_k^{\mathsf T}H\boldsymbol u=0$ for $k\ge 1$
and $\boldsymbol u^{\mathsf T}H_{\mathrm{off}}\boldsymbol u
=2\sum_i C_i$, we obtain
\begin{equation}\label{eq:symmetriccurvaturecomplete}
 \alpha''=\frac{1}{2e^2}\left\{
 \sum_{i=1}^{n-1}C_i-
 \sum_{k=1}^{n-1}
 \frac{(\boldsymbol u^{\mathsf T}V\boldsymbol u_k)^2}{\gamma_k}
 \right\}.
\end{equation}

Let $D_h=\operatorname{diag}(h_i)$ and define the conditioned generator
\[
 \mathcal Q=D_h^{-1}KD_h+\alpha I.
\]
It is conservative and irreducible, and is reversible with invariant
law $\boldsymbol m$ and edge conductances $C_i$.
Use the inner product $\langle\boldsymbol a,\boldsymbol b\rangle_m
=\sum_i m_i a_i b_i$.
For $\boldsymbol g=\boldsymbol v-\bar v\boldsymbol1$, solve
\[
 -\mathcal Q\boldsymbol z=\boldsymbol g,\qquad
 \sum_i m_i z_i=0.
\]
This solution exists uniquely because $\boldsymbol g$ is centred
and $-\mathcal Q$ is positive definite on the mean-zero subspace.
Every inverse of $-\mathcal Q$ below is restricted to that subspace;
the generator is singular on the full space.
Multiplying the first $i$ equations by their invariant weights and
summing gives
\[
 C_i(z_i-z_{i+1})=F_i.
\]
The Dirichlet-energy identity, counting each edge once, is
\[
 \langle\boldsymbol g,\boldsymbol z\rangle_m
 =\sum_{i=1}^{n-1}C_i(z_i-z_{i+1})^2
 =\sum_{i=1}^{n-1}\frac{F_i^2}{C_i}.
\]
Writing $D_u=\operatorname{diag}(u_i)$, the similarity
$D_u\mathcal QD_u^{-1}=H+\alpha I$ holds. Moreover,
$D_u\boldsymbol g$ is the orthogonal projection of
$V\boldsymbol u$ onto $\boldsymbol u^\perp$. Therefore
\[
 \langle\boldsymbol g,(-\mathcal Q)^{-1}\boldsymbol g\rangle_m
 =\sum_{k=1}^{n-1}
 \frac{(\boldsymbol u^{\mathsf T}V\boldsymbol u_k)^2}{\gamma_k}.
\]
Substitution into~\eqref{eq:symmetriccurvaturecomplete} proves the
identity in~\eqref{eq:edgecurvaturecomplete}.
Proposition~\ref{prop:strictedgeboundscomplete} makes every summand
strictly positive, proving the strict inequality.
\end{proof}

\begin{remark}
Kingman's log-convexity theorem for the spectral radius of nonnegative
matrices~\cite{Kingman1961} and Cohen's convexity theorem for diagonal
perturbations of essentially nonnegative matrices~\cite{Cohen1981},
as developed further by Altenberg~\cite{Altenberg2012}, provide related
background but do not directly imply
Theorem~\ref{thm:homogeneousconvexitycomplete}.
In the present model, varying the local extinction coefficient changes
both the diagonal and the lower off-diagonal entries of the generator.
Moreover, convexity of the extinction rate corresponds to concavity
of the dominant eigenvalue of the transient generator. The proof above
instead uses the specific birth--death structure of the logistic model.

The curvature result alone does not determine the seasonal response
at every frequency. Strictness requires $n\ge2$ and $c>0$: for $n=1$ or $c=0$ the
pure-death extinction rate is $\alpha=e$, with zero curvature.
\end{remark}

We next ask how the extinction rate responds to changes in both
coefficients. Positive homogeneity allows us to pass from curvature
in one coefficient to joint convexity, in the spirit of
Altenberg's dual convexity lemma~\cite[Lemma~1 of the arXiv version]{Altenberg2012}.

\begin{corollary}[Joint convexity]
For every $n\ge2$, the function $(c,e)\mapsto\alpha_n(c,e)$ is jointly
convex on $(0,\infty)^2$, and strictly convex along any nontrivial line
segment not lying on a ray through the origin. Its Hessian is
\begin{equation}\label{eq:jointcurvature}
 \nabla^2\alpha_n(c,e)=\frac{\partial_e^2\alpha_n(c,e)}{c^2}
 \begin{pmatrix}e^2&-ce\\-ce&c^2\end{pmatrix}.
\end{equation}
\end{corollary}
\begin{proof}
The generator depends linearly on $c$ and $e$, so
$K(rc,re)=rK(c,e)$ and $\alpha_n(rc,re)=r\alpha_n(c,e)$ for $r>0$.
The principal eigenvalue is simple and hence locally analytic in both
coefficients. Suppressing the subscript $n$, Euler's identity
$c\alpha_c+e\alpha_e=\alpha$ gives, on differentiation,
\[
 c\alpha_{cc}+e\alpha_{ce}=0,\qquad
 c\alpha_{ce}+e\alpha_{ee}=0.
\]
These identities yield~\eqref{eq:jointcurvature}. For a direction
$(a,b)^{\mathsf T}$ the corresponding quadratic form is
$\alpha_{ee}(ea-cb)^2/c^2$, which is nonnegative by
Theorem~\ref{thm:homogeneousconvexitycomplete} and vanishes only in the
radial direction. On a nontrivial line segment with direction $(a,b)$,
the expression $ea-cb$ is constant; it vanishes precisely when the
segment lies on a ray through the origin. This proves the strictness
assertion. On such rays the function is linear by positive homogeneity.
\end{proof}

We can now return to the seasonal comparison. There are finitely many
spectral gaps, all positive, so each filter in
\eqref{eq:seasonalspectral} tends to one as $\tau\to\infty$.
By Proposition~\ref{prop:seasonalresolvent} and
Theorem~\ref{thm:homogeneousconvexitycomplete}, for every fixed
$n\ge2$ and $c,e>0$,
\[
 \lim_{\tau\to\infty}b(\tau)=\frac12\partial_e^2\alpha_n(c,e)>0.
\]
In particular, $b(\tau)>0$ for all sufficiently large $\tau$.
This is a statement about the quadratic amplitude coefficient at fixed
number of patches. It does not assert uniformity of the amplitude remainder
as the season length increases. The remaining question is whether
this sign persists for seasons of any length.

\section{General resolvent positivity}
\label{sec:generalresolvent}
To extend the long-season comparison to arbitrary season lengths,
we shall establish the positivity of the single-frequency response
$\mathcal F$ introduced in Section~\ref{sec:seasonalresolvent}.
By the Fourier representation, this is sufficient to determine the
sign of the quadratic coefficient for every season length.
The proof uses the edge bounds established in the preceding section
and imposes no restriction on the ratio $c/e$.

\begin{theorem}[Logistic resolvent positivity]\label{thm:generalresolvent}
For every $n\ge2$ and $c,e>0$,
\begin{equation}
 \mathcal F(s)>0\quad(s\ge 0),\qquad b(\tau)>0\quad(\tau>0).
\end{equation}
\end{theorem}
\paragraph{Proof roadmap.}
We establish the theorem through a sequence of intermediate
results, completing its proof in
Section~\ref{subsec:weightedprefix}.
The proof transfers the spectral response to the edges of the conditioned
birth--death chain. A frequency-independent energy identity then reduces
positivity of the resolvent to local coefficients $\mathcal R_i$. A
commutator identity and a weighted-prefix argument show that every
$\mathcal R_i$ is strictly positive.

\paragraph{Exact edge-space reformulation.}
The spectral formula contains weights of potentially different signs.
Our first step is to express the response in terms of the edges between
successive occupancy states, where the inequalities proved in
Section~\ref{sec:curvature} can be used directly.
Retain $m_i,C_i,F_i,G_i$ from
Section~\ref{subsec:edgeconvexitycomplete}. Define edge vectors
\[
 p_i=\sqrt{C_i},\qquad q_i=\frac{F_i}{\sqrt{C_i}},\qquad
 r_i=\frac{G_i}{\sqrt{C_i}},\qquad q=p-2er.
\]
For a state vector $y$, define the $(n-1)$-by-$n$ matrix $B$ by
\[
 (By)_i=\sqrt{C_i}\left(\frac{y_i}{u_i}-\frac{y_{i+1}}{u_{i+1}}\right),
 \qquad J=BB^{\mathsf T}.
\]
Then $B^{\mathsf T}B=\lambda_0I-H$, and $J$ is positive definite,
with eigenvalues $\gamma_1,\ldots,\gamma_{n-1}$. Its entries are
\[
 J_{ii}=C_i\left(\frac1{m_i}+\frac1{m_{i+1}}\right), \qquad
 J_{i,i+1}=J_{i+1,i}=-\frac{\sqrt{C_iC_{i+1}}}{m_{i+1}},
\]
with all other entries zero. For $s\ge 0$, put
$W_s=J^2(J^2+sI)^{-1}$.
\begin{proposition}
For every $s\ge 0$,
\begin{equation}\label{eq:generaledgeresolvent}
 \mathcal F(s)=\frac{p^{\mathsf T}W_sp-q^{\mathsf T}W_sq}{4e^2}
 =\frac1e r^{\mathsf T}W_s(p-er).
\end{equation}
\end{proposition}
\begin{proof}
Put $N=\operatorname{diag}(1,\ldots,n)$,
$V=\operatorname{diag}(\beta_i-ei)$,
$\nu_k=u^{\mathsf T}Nu_k$ and $\zeta_k=u^{\mathsf T}Vu_k$.
The fixed-baseline derivative $T=SDS^{-1}$ satisfies
\[
 T=\frac{H+V-[H,N]}{2e},\qquad [H,N]=HN-NH,
\]
so that
\[
 a_k=\frac{\gamma_k^2\nu_k^2-\zeta_k^2}{4e^2\gamma_k}.
\]
The vectors $Bu_k/\sqrt{\gamma_k}$ form an orthonormal edge
eigenbasis. Since $BNu=-p$ and
$B^{\mathsf T}q=(V-\bar v I)u$, the edge-basis coefficients of
$p,q$ are $-\sqrt{\gamma_k}\nu_k$ and
$\zeta_k/\sqrt{\gamma_k}$, respectively. Expanding the first
quadratic-form difference in this basis proves
\eqref{eq:generaledgeresolvent}; substituting $q=p-2er$ proves the
second equality.
\end{proof}

Thus resolvent positivity is equivalently the model-specific inequality
\[
 r^{\mathsf T}J^2(J^2+sI)^{-1}(p-er)>0.
\]
The sign will follow from the local energy and prefix identities below.
The established bounds $0<F_i<C_i$ give $0<2eG_i<C_i$, hence
$r_i>0$ and $p_i-er_i>0$. At $s=0$ the bilinear form is
\[
 \sum_{i=1}^{n-1}G_i\left(1-\frac{eG_i}{C_i}\right)>0.
\]
For $s>0$, positive definiteness of $W_s$ does not establish the sign
of a bilinear form involving two different vectors. Nor is $W_s$
generally entrywise nonnegative. A proof must exploit the dependence
of $G_i/C_i$ on the logistic principal eigenfunction and on $J$,
not just pointwise positivity or generic matrix properties.

\subsection{A frequency-independent energy identity}

To overcome this difficulty, we seek an expression in which the
frequency enters only through squared moduli. The sign can then be
established by bounds on coefficients determined entirely by the
homogeneous chain.

Put $r=n-1$ and retain $m,C,G,\eta$ from
Section~\ref{subsec:edgeconvexitycomplete}. Define
\[
 t_i=G_i/C_i,\quad d_i=\eta_i-\eta_{i+1},\quad f_i=1-et_i,
 \qquad \langle x,y\rangle_C=\sum_i C_i\overline{x_i}y_i.
\]
The established shape and prefix bounds give $\eta_i>0$, $d_i\ge 0$
and $0<t_i<1/(2e)$, so $f_i>0$.
The conditioned occupancy generator is
$\mathcal Q=D_h^{-1}KD_h+\alpha I$, where $D_h=\operatorname{diag}(h_i)$.
Its upward and downward rates are
\[
 a_i^+=\beta_i h_{i+1}/h_i,\qquad
 a_i^-=ei h_{i-1}/h_i,\qquad a_1^-=a_n^+=0.
\]
Define the weighted edge operator
\[
 (\mathcal A z)_i=(a_i^++a_{i+1}^-)z_i
       -a_i^-z_{i-1}-a_{i+1}^+z_{i+1},\qquad 1\le i\le r,
\]
with zero-coefficient boundary terms omitted. If
$P_C=\operatorname{diag}(\sqrt{C_i})$, then
$\mathcal A=P_C^{-1}JP_C$, so it is positive definite and self-adjoint
in the displayed inner product. The prefix equations, with $G_0=G_n=0$,
give
\[
 a_i^+t_i-a_i^-t_{i-1}=\eta_i-\bar\eta,
 \qquad \mathcal A t=d.
\]
The first equation is a state equation with missing boundary terms zero;
subtracting its versions at states $i$ and $i+1$ proves the second.
The edge resolvent identity~\eqref{eq:generaledgeresolvent} becomes
\[
 \mathcal F(s)=\frac1e\langle t,
 \mathcal A^2(\mathcal A^2+sI)^{-1}f\rangle_C.
\]
For $\omega\ge 0$, self-adjointness and $\mathcal A t=d$ therefore give
\begin{equation}\label{eq:weightedtransfer}
 e\mathcal F(\omega^2)=\operatorname{Re}\langle d,
 (\mathcal A+\mathrm i\omega I)^{-1}f\rangle_C.
\end{equation}
Put
\[
 \mathcal R_i=f_i(\mathcal A d)_i+d_i(\mathcal A f)_i,
 \qquad L_i=C_iC_{i+1}/m_{i+1}.
\]
\begin{proposition}[Energy identity]\label{prop:localenergy}
For $y=(\mathcal A+\mathrm i\omega I)^{-1}f$ and $z_i=y_i/f_i$,
\begin{equation}\label{eq:localenergyidentity}
 2e\mathcal F(\omega^2)
 ={}\sum_{i=1}^r C_i\mathcal R_i|z_i|^2
 +\sum_{i=1}^{r-1}L_i(d_if_{i+1}+d_{i+1}f_i)
                  |z_i-z_{i+1}|^2.
\end{equation}
If every $\mathcal R_i>0$, then $\mathcal F(s)>0$ for all $s\ge 0$
and $b(\tau)>0$ for all $\tau>0$.
\end{proposition}
\begin{proof}
Set $X=\operatorname{diag}(d_i/f_i)$ and
$\mathcal E=(X\mathcal A+\mathcal A X)/2$. Since $Xf=d$ and
$f=(\mathcal A+\mathrm i\omega I)y$, equation~\eqref{eq:weightedtransfer}
gives
\[
 e\mathcal F(\omega^2)
 =\operatorname{Re}\langle Xf,y\rangle_C
 =\operatorname{Re}\bigl(\langle\mathcal A y,Xy\rangle_C
       -\mathrm i\omega\langle y,Xy\rangle_C\bigr)
 =\langle y,\mathcal E y\rangle_C.
\]
Here $X$ is self-adjoint in the $C$-weighted inner product, which is
conjugate-linear in its first argument, so the frequency term is purely
imaginary. The entries satisfy
\[
 (\mathcal E f)_i=\mathcal R_i/(2f_i),\qquad
 C_i\mathcal E_{i,i+1}=-\tfrac12L_i(d_i/f_i+d_{i+1}/f_{i+1}).
\]
Expanding the squares in the weighted tridiagonal form yields
\[
 \langle fz,\mathcal E(fz)\rangle_C
 =\sum_i C_if_i(\mathcal E f)_i|z_i|^2
 -\sum_{i=1}^{r-1}C_i\mathcal E_{i,i+1}f_if_{i+1}
                           |z_i-z_{i+1}|^2.
\]
Substitution proves the identity. Its second sum is nonnegative.
If every $\mathcal R_i>0$, the first is strictly positive because
$y\ne0$. The seasonal conclusion follows from
\eqref{eq:seasonalresolvent}.
\end{proof}

\subsection{Eliminating the neighbouring differences}
By the energy identity, it suffices to establish $\mathcal R_i>0$ for
each edge. We now use the logistic form of the birth rates to express
these coefficients in terms of the local values of $\eta$, $d$ and
$t$, rather than differences involving neighbouring edges.

Write
\[
 a=\frac{2c}{n},\qquad
 k_j=e-c+\frac{c(2j+1)}n,\quad 0\le j<n.
\]
\begin{lemma}\label{lem:logisticcommutator}
For $1\le i\le n$,
\[
 (\mathcal Q\eta)_i=k_{i-1}\eta_i-\alpha.
\]
For $1\le i<n$,
\begin{equation}\label{eq:logisticAd}
 (\mathcal A d)_i=a\eta_{i+1}-k_{i-1}d_i,
 \qquad d_i>0.
\end{equation}
Moreover,
\begin{equation}\label{eq:logisticR}
 \mathcal R_i=a(f_i\eta_{i+1}+d_i)+ed_i^2+et_i k_{i-1}d_i.
\end{equation}
\end{lemma}
\begin{proof}
Let $(Dg)_i=i(g_{i-1}-g_i)$, with $g_0=0$, so $K=K_{\rm birth}+eD$.
Direct multiplication of the tridiagonal matrices gives
\[
 [K,D]=-K+\operatorname{diag}(k_0,\ldots,k_{n-1})D.
\]
For example, the upper diagonal is $-\beta_i$, the lower diagonal
is $-i(\beta_i-\beta_{i-1})$, and the diagonal is
$\beta_i+i(\beta_i-\beta_{i-1})$, on both sides.
Since $Dh=-D_h\eta$ and $Kh=-\alpha h$,
\[
 \mathcal Q\eta=-D_h^{-1}[K,D]h
 =-\alpha\boldsymbol1+\operatorname{diag}(k_0,\ldots,k_{n-1})\eta.
\]
For $(\nabla g)_i=g_i-g_{i+1}$, direct subtraction gives
$\mathcal A\nabla g=-\nabla\mathcal Q g$. Applying this to $g=\eta$ and using
$k_i-k_{i-1}=a$ proves the identity in~\eqref{eq:logisticAd}.
If $d_i=0$, the nonpositive off-diagonal entries of $\mathcal A$ and
$d\ge 0$ would give $(\mathcal A d)_i\le 0$, whereas~\eqref{eq:logisticAd} gives
$(\mathcal A d)_i=a\eta_{i+1}>0$. Thus $d_i>0$.

The eigenfunction equation gives
$a_i^+-a_i^-=\beta_i-ei-\alpha+2e\eta_i$, including the endpoints.
Consequently $\mathcal A\boldsymbol1=k+2ed$, where the edge vector $k$
has entries $k_i$, $1\le i<n$. Since $\mathcal A t=d$,
$\mathcal A f=k+ed$. Substitute this and~\eqref{eq:logisticAd} into $\mathcal R_i$, and use
$k_i-f_i k_{i-1}=a+et_i k_{i-1}$, to obtain~\eqref{eq:logisticR}.
\end{proof}

For every edge satisfying $k_{i-1}\ge 0$ we immediately obtain
$\mathcal R_i>0$, since every term on the right of~\eqref{eq:logisticR}
is nonnegative and the first is strictly positive. It remains to
control the potentially negative term when $k_{i-1}<0$.

\subsection{A weighted-prefix identity and general positivity}
\label{subsec:weightedprefix}
The two terms involving $ed_i$ in~\eqref{eq:logisticR} can be treated
together if we establish the sign of $d_i+k_{i-1}t_i$. The following
identity provides the required bound by summing the eigenfunction
relations over the states on one side of an edge.

\begin{lemma}\label{lem:weightedprefix}
For $1\le i<n$, put $M_i=\sum_{j=1}^i m_j$. Then
\begin{equation}
\label{eq:weightedprefix}
 C_i(d_i+k_{i-1}t_i)
 =(\alpha-k_{i-1}\bar\eta)M_i
 +\sum_{j=1}^i m_j(k_{i-1}-k_{j-1})\eta_j.
\end{equation}
In particular, $d_i+k_{i-1}t_i>0$ for every edge.
\end{lemma}
\begin{proof}
The commutator identity gives
$(\mathcal Q\eta)_j=k_{j-1}\eta_j-\alpha$.
Multiply by $m_j$ and sum over $1\le j\le i$. Reversibility
cancels the internal edges, leaving
\[
 -C_id_i=\sum_{j=1}^i m_jk_{j-1}\eta_j-\alpha M_i.
\]
Add $k_{i-1}C_it_i=k_{i-1}G_i$, and use
$G_i=\sum_{j=1}^i m_j(\eta_j-\bar\eta)$ to obtain
\eqref{eq:weightedprefix}. If $k_{i-1}\ge 0$, the asserted
strict inequality follows from $d_i,t_i>0$. If $k_{i-1}<0$,
the first term on the right of~\eqref{eq:weightedprefix} is
strictly positive, since $\alpha,\bar\eta,M_i>0$.
Every summand is nonnegative because $k_j$ increases with $j$
and $m_j,\eta_j>0$. This proves the assertion in both cases.
\end{proof}

We have now obtained all the bounds needed to determine the sign of
the energy expression, including on edges where $k_{i-1}<0$.

\begin{proof}[Proof of Theorem~\ref{thm:generalresolvent}]
Writing $a=2c/n$, equation~\eqref{eq:logisticR} becomes
\[
 \mathcal R_i=a(f_i\eta_{i+1}+d_i)
       +ed_i(d_i+k_{i-1}t_i)>0
\]
by Lemma~\ref{lem:weightedprefix} and the previously established
positivity of $f_i,\eta_i,d_i$.
The local energy identity~\eqref{eq:localenergyidentity} gives
$\mathcal F(s)>0$ for every $s\ge 0$. The positive weights
in~\eqref{eq:seasonalresolvent} then give $b(\tau)>0$.
\end{proof}

\paragraph{A stronger positivity property.}
The energy argument is related to the positive-real lemma of linear
systems theory~\cite[Section~2.7.2]{Boyd1994}. In fact, the diagonal
multiplier constructed above yields the stronger statement
\[
 G(\zeta):=\langle d,(\mathcal A+\zeta I)^{-1}f\rangle_C,
 \qquad \operatorname{Re}G(\zeta)>0\quad(\operatorname{Re}\zeta\ge 0).
\]
To see this, retain $X$ and $\mathcal E$ from the proof of
Proposition~\ref{prop:localenergy} and put
$y=(\mathcal A+\zeta I)^{-1}f$. Since $Xf=d$ and $X$ is self-adjoint
in the weighted inner product,
\[
 \operatorname{Re}G(\zeta)=\langle y,\mathcal E y\rangle_C
       +(\operatorname{Re}\zeta)\langle y,Xy\rangle_C>0.
\]
Here $X$ is positive definite by $d_i,f_i>0$, and the energy identity
with $\mathcal R_i>0$ shows that $\mathcal E$ is positive definite
in the weighted inner product. The construction of the diagonal multiplier and the proof of
positive definiteness of $\mathcal E$ depend on the specific logistic
birth--death structure.

\paragraph{Effect of small seasonal amplitudes.}
For every fixed $n\ge2$ and $c,e,\tau>0$, there exists
$A_*\in(0,e)$ such that $\alpha(A)>\alpha(0)$ whenever
$0<|A|<A_*$. This follows from $b(\tau)>0$ and
\eqref{eq:rateresponse}. It is independent of the starting season,
but no uniform choice of $A_*$ over parameters or numbers of patches,
and no finite-amplitude ordering, is asserted.

\subsection{General periodic perturbations}
The sign of the rate response is therefore independent of season
length. We next ask how far this conclusion extends beyond the
two-season model. The all-frequency result allows the square-wave
assumption to be removed for the asymptotic extinction rate and, in
fact, allows both coefficients to vary simultaneously. Write $K=cL+eD$, where $D$ is
as defined in Section~\ref{sec:response} and
\[
 (Lz)_i=i(1-i/n)(z_{i+1}-z_i)\quad(1\le i<n),\qquad (Lz)_n=0.
\]

\begin{corollary}[Simultaneous periodic perturbations]
\label{cor:generalperiodicrate}
Fix $n\ge2$, $c,e>0$ and $P>0$. Let $g_c$ and $g_e$ be bounded,
measurable, real-valued $P$-periodic functions with mean zero. For
\[
 c_A(t)=c+Ag_c(t),\qquad e_A(t)=e+Ag_e(t),
\]
let $\alpha_{g_c,g_e}(A)$ denote the asymptotic extinction rate for
sufficiently small $|A|$. Put
\[
 h(t)=g_e(t)-\frac ec g_c(t),\qquad \omega_0=2\pi/P,\qquad
 \widehat h_m=\frac1P\int_0^P h(t)e^{-\mathrm i m\omega_0t}\,\dd t.
\]
Then
\begin{align}
 \alpha_{g_c,g_e}(A)&=\alpha_n(c,e)+b_{c,e}A^2+O(A^3),
 \label{eq:generalperiodicexpansion}\\
 b_{c,e}&=2\sum_{m=1}^\infty |\widehat h_m|^2
       \mathcal F(m^2\omega_0^2).\label{eq:generalperiodiccoefficient}
\end{align}
If $h$ is nonzero on a set of positive measure, then $b_{c,e}>0$ and
$\alpha_{g_c,g_e}(A)>\alpha_n(c,e)$ for all sufficiently small nonzero
$A$. If $h=0$ almost everywhere, the extinction rate is exactly
$\alpha_n(c,e)$ for every amplitude for which the coefficients are
nonnegative almost everywhere.
\end{corollary}
\begin{proof}
For sufficiently small $|A|$ the coefficients are positive almost
everywhere, so Proposition~\ref{prop:periodicrate} applies. The period
matrix is analytic in $A$ by the uniformly convergent iterated-integral
series for the transition matrix on $[0,P]$. Its principal eigenvalue
is simple, so the extinction rate and a normalised principal periodic
left Floquet profile are analytic near $A=0$.
In the fixed symmetric coordinates of
Section~\ref{sec:seasonalresolvent}, put $T_c=SLS^{-1}$, retaining
$T=SDS^{-1}$. Since $H=cT_c+eT$, the transformed perturbed generator is
$H+AB(t)$, where
\[
 B(t)=g_c(t)T_c+g_e(t)T=\frac{g_c(t)}c H+h(t)T.
\]
The periodic profile satisfies
$p_A'=p_A(H+AB(t))+\alpha_{g_c,g_e}(A)p_A$ almost everywhere,
with $p_0=u^{\mathsf T}$. Expand it as
$p_A=u^{\mathsf T}+A\sum_{k=0}^{n-1}y_k(t)u_k^{\mathsf T}+O(A^2)$.
Use angle brackets to denote period averages and put
$q(t)=u^{\mathsf T}B(t)u$. The principal first-order equation is
\[
 y_0'=q(t)+\alpha_{g_c,g_e}'(0).
\]
Both perturbation profiles have zero mean, so $\langle q\rangle=0$;
periodicity gives $\alpha_{g_c,g_e}'(0)=0$ and
$\langle qy_0\rangle=\langle y_0'y_0\rangle=0$.
For $k\ge 1$, orthogonality of the eigenvectors of $H$ gives
\[
 u^{\mathsf T}B(t)u_k=h(t)u^{\mathsf T}Tu_k,\qquad
 u_k^{\mathsf T}B(t)u=h(t)u_k^{\mathsf T}Tu.
\]
Consequently $y_k'+\gamma_k y_k=h(t)u^{\mathsf T}Tu_k$ and
\[
 \widehat y_{k,m}=
 \frac{(u^{\mathsf T}Tu_k)\widehat h_m}{\gamma_k+\mathrm i m\omega_0}.
\]
Parseval's identity and the reality of $h$ give
\[
 \langle hy_k\rangle=2(u^{\mathsf T}Tu_k)
 \sum_{m=1}^\infty |\widehat h_m|^2
 \frac{\gamma_k}{\gamma_k^2+m^2\omega_0^2}.
\]
Averaging the principal second-order equation eliminates the derivative
of the second-order periodic component and gives
\[
 b_{c,e}=-\langle qy_0\rangle
 -\sum_{k=1}^{n-1}(u_k^{\mathsf T}Tu)\langle hy_k\rangle.
\]
The first term vanishes, and the definition of $a_k$ gives
\eqref{eq:generalperiodiccoefficient}. The series is absolutely
convergent since $h$ is square-integrable and $\mathcal F$ is bounded.
If $h$ is nonzero on a set of positive measure, its zero mean and reality imply
that at least one $\widehat h_m$ with $m\ge 1$ is nonzero.
Theorem~\ref{thm:generalresolvent} then gives $b_{c,e}>0$.
Analyticity gives~\eqref{eq:generalperiodicexpansion} and the local
inequality.

If $h=0$ almost everywhere, the perturbed generator is
$K_A(t)=[1+Ag_c(t)/c]K$. The generators commute, and the transition
matrix over a period is
\[
 U_A(0,P)=\exp\left(K\int_0^P[1+Ag_c(t)/c]\,\dd t\right)=e^{PK}.
\]
The integrals of both coefficients over a period are positive and
unchanged. Proposition~\ref{prop:periodicrate} therefore gives the
asserted exact equality for every admissible amplitude.
\end{proof}

For a perturbation of local extinction alone, $h=g_e$, recovering the
single-coefficient formula; for a perturbation of colonisation alone,
$h=-(e/c)g_c$, so the quadratic coefficient is $e^2/c^2$ times that for
the same absolute perturbation profile of local extinction. For the
equal-length extinction square wave the squared Fourier coefficients
recover~\eqref{eq:seasonalresolvent}, and season-exchange symmetry
improves the remainder to $O(A^4)$. For general profiles the remainder
need not have this improved order. The corollary also includes two
seasons of unequal length with time-weighted mean coefficients. It
does not assert an analogous sign result for expected extinction time.

\paragraph{Relative amplitude and phase.}
For example, consider sinusoidal perturbations with relative amplitudes
$r_c,r_e\ge 0$, frequency $\omega_0=2\pi/P$ and phase difference $\phi$:
\[
 g_c(t)=cr_c\cos(\omega_0t),\qquad
 g_e(t)=er_e\cos(\omega_0t+\phi).
\]
Only the Fourier modes $m=\pm1$ contribute, and
\begin{equation}
 b_{c,e}=\frac{e^2}{2}(r_c^2+r_e^2-2r_cr_e\cos\phi)
           \mathcal F(\omega_0^2).
\end{equation}
For fixed positive relative amplitudes and frequency, the quadratic
response is largest for opposite phases and smallest for equal phases.
For positive relative amplitudes it vanishes precisely when the
amplitudes agree and the profiles are in phase. In that case the ratio
of the two coefficients is unchanged
where the common multiplier is positive, and the process undergoes a
deterministic change of time, leaving the period matrix unchanged.

\subsection{A first-passage interpretation}
Having determined the sign of the response at every frequency, we
turn to its magnitude. A probabilistic representation will allow us
to compare the response at nonzero frequencies with its zero-frequency
limit, without needing to assume that the modal weights are positive.

The conditioned-chain and first-passage methods of Ross and
Pollett~\cite{RP2006} motivate the following auxiliary construction.
Their phase changes are triggered by population thresholds, unlike our
deterministic seasonal switching. The auxiliary chain below is on edges,
not the original occupancy process.
\begin{proposition}
Let $D_t=\operatorname{diag}(t_i)$ and
$\mathcal B=D_t^{-1}\mathcal A D_t$. Then $-\mathcal B$ is a
transient birth--death subgenerator with killing rates
$\kappa_i=d_i/t_i$. Its absorption time $\zeta$, started with law
\[
 \nu_i=C_it_if_i/Z,\qquad Z=\sum_jC_jt_jf_j=e\mathcal F(0),
\]
satisfies
\[
 \mathcal F(\omega^2)=\mathcal F(0)\E_\nu[\cos(\omega\zeta)],
 \qquad\omega\ge 0.
\]
\end{proposition}
\begin{proof}
Since $\mathcal A t=d$, we have
$\mathcal B\boldsymbol1=\kappa\ge 0$. Its off-diagonal entries are
nonpositive and its eigenvalues are the positive gaps, so
$-\mathcal B$ is a transient subgenerator and absorption is almost
surely finite. It is reversible in the measure $\rho_i=C_it_i^2$.
This is a reversible measure, not an invariant probability for the killed
chain. Put $g_i=f_i/t_i$. Transforming the resolvent in
\eqref{eq:weightedtransfer} and using symmetry in the $\rho$-weighted
bilinear pairing gives, for $\operatorname{Re}z\ge 0$,
\[
 \langle d,(\mathcal A+zI)^{-1}f\rangle_C
 =\sum_i\rho_i g_i[(\mathcal B+zI)^{-1}\kappa]_i
 =\sum_i C_it_if_i\E_i[e^{-z\zeta}].
\]
Here the pairing is extended bilinearly without complex conjugation;
its first argument on the left is real. The last equality follows by
integrating the killing density. At zero the edge identity gives
$Z=e\mathcal F(0)$; taking real parts at $z=\mathrm i\omega$ proves
the assertion.
\end{proof}
\begin{corollary}
For every integer $j\ge 1$,
\[
 \sum_k\frac{a_k}{\gamma_k^{2j}}
 =\frac{\mathcal F(0)}{(2j)!}\E_\nu[\zeta^{2j}]>0.
\]
In particular, $\mathcal F'(0)<0$, and
$|\mathcal F(s)|<\mathcal F(0)$ for every $s>0$.
\end{corollary}
\begin{proof}
The finite transient chain has an exponentially decaying survival
probability. Compare Taylor coefficients of its cosine transform and
the finite modal resolvent. All even moments are positive. The absorption
time has a density, so its cosine expectation is strictly between
$-1$ and $1$ at every positive frequency.
\end{proof}
A positive absorption-time density need not have a positive cosine
transform. Thus this representation does not prove the unrestricted
positivity theorem. If $\ell_i,r_i^+$ are the left and right transition rates of
$-\mathcal B$, first-step conditioning gives the scalar recurrence
\[
 (z+\ell_i+r_i^++\kappa_i)\phi_i(z)
 =\kappa_i+\ell_i\phi_{i-1}(z)+r_i^+\phi_{i+1}(z),
 \qquad \phi_i(z)=\E_i[e^{-z\zeta}],
\]
with missing boundary rates zero.

\begin{figure}[htbp]
\centering
\includegraphics[width=0.98\textwidth]{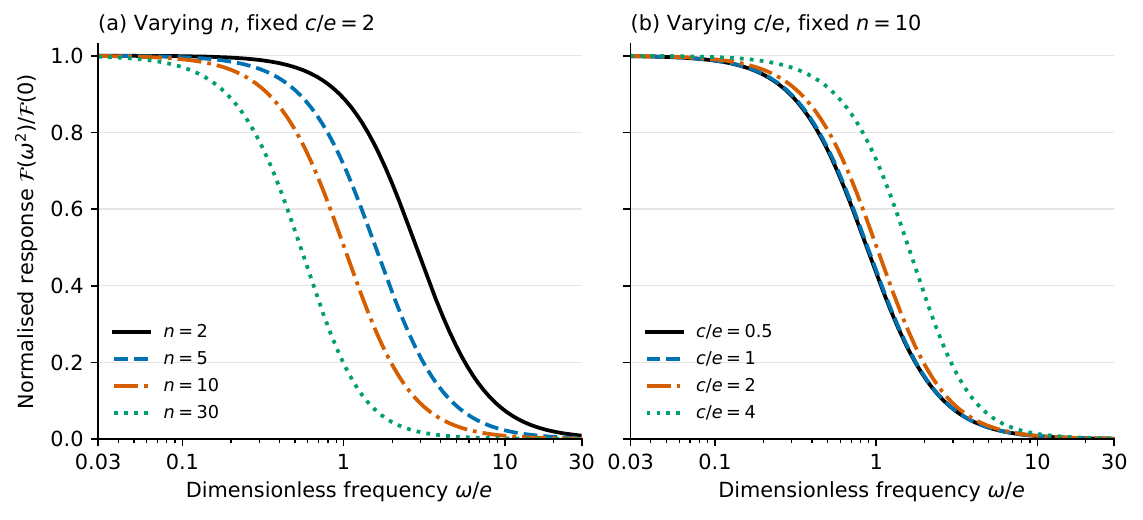}
\caption{Normalised frequency response
$\mathcal F(\omega^2)/\mathcal F(0)$ of the asymptotic extinction rate to
small periodic perturbations. Panel~(a) varies the number of patches
($n=2,5,10,30$) with $c/e=2$; panel~(b) varies the baseline rate ratio
($c/e=0.5,1,2,4$) with $n=10$. The horizontal axis shows dimensionless
angular frequency $\omega/e$ on a logarithmic scale. The curves are
calculated from the modal representation, setting $e=1$; they illustrate
the relative magnitude of the response, rather than an ordering of
absolute extinction rates.}
\label{fig:frequencyresponse}
\end{figure}

\paragraph{Illustration of the frequency response.}
Figure~\ref{fig:frequencyresponse} illustrates the magnitude of the response
relative to its zero-frequency value. By the preceding results,
$0<\mathcal F(\omega^2)/\mathcal F(0)<1$ for $\omega>0$, and the modal
representation shows that the ratio tends to zero as $\omega\to\infty$.
For $c/e=2$ and $\omega/e=1$, the normalised response is approximately
$0.89$, $0.72$, $0.50$ and $0.20$ for $n=2,5,10$ and $30$, respectively.
Rapid environmental fluctuations therefore have a smaller quadratic
effect than sufficiently slow fluctuations (for fixed relative amplitude
and baseline coefficients). The examples illustrate how the frequency
range over which attenuation occurs depends on the number of patches
and the baseline rate ratio. They do not establish global monotonicity
in frequency or a general ordering with respect to either model parameter.

%ACCESSIBILITY TEXT FOR FIGURE 2
%Two panels show the normalised response against dimensionless frequency
%on a logarithmic scale. The curves are positive, close to one at low
%frequencies and close to zero at high frequencies. In panel (a) the
%relative response drops earlier for larger patch numbers at c/e=2.
%In panel (b), the curves for c/e=0.5 and 1 nearly coincide, while the
%curve for c/e=4 falls more slowly over the illustrated range.

\FloatBarrier
\section{The fixed-phase expected-extinction-time response}
\label{sec:meanclassification}
The extinction-rate theorem does not determine the sign of the
expected-extinction-time response.
As in~\eqref{eq:meanresponse}, observation begins with the lower
local extinction coefficient.
Put $L=-K(e)$ and $\boldsymbol z=-D\boldsymbol u_0$. Then
\begin{equation}\label{eq:meanfilter}
 \boldsymbol v=L^{-1}\tanh(\tau L/2)\boldsymbol z
 =\frac4\tau\sum_{m=0}^\infty
 \left(L^2+\frac{(2m+1)^2\pi^2}{\tau^2}I\right)^{-1}
 \boldsymbol z.
\end{equation}
Indeed, $J_\tau=L^{-1}(I-e^{-\tau L})$ in
\eqref{eq:meanresponse}; the second equality is the scalar partial-fraction expansion of
$\tanh$, applied through the spectral representation of the reversible
matrix $L$. The series converges absolutely.

To extend the opposing persistence rankings beyond two patches,
we need the sign of each component of $\boldsymbol v$. The filter
representation reduces this question to the positivity of resolvent
vectors, which can be established explicitly for three and four patches.

\begin{proposition}\label{prop:smallmean}
For $n=3,4$ and every $c,e,\tau>0$, $\boldsymbol v>\boldsymbol0$.
\end{proposition}
\begin{proof}
By~\eqref{eq:meanfilter}, it is enough to show that
$(L^2+sI)^{-1}\boldsymbol z$ is componentwise positive for every $s\ge 0$.
After scaling $L=e\widehat L$, the required resolvent vectors for $n=3,4$
admit exact polynomial representations with positive coefficients; the
explicit calculations are given in Appendix~\ref{app:smallmean}. Since
$\widehat L_n^{-1}>0$ and
$\det(\widehat L_n^2+yI)>0$ for $y\ge 0$, both resolvent vectors are
strictly positive. Every term in~\eqref{eq:meanfilter} is therefore
componentwise positive.
\end{proof}

Combining this result with the general extinction-rate theorem gives
the same opposing persistence rankings as for two patches.

\begin{corollary}
For $n=3,4$ and each fixed $c,e,\tau>0$, there exists $A_*\in(0,e)$
such that
\[
 u_{A,i}(0)>u_{0,i}\quad(1\le i\le n),\qquad
 \alpha(A)>\alpha(0),\qquad 0<A<A_*.
\]
\end{corollary}
\begin{proof}
Combine Proposition~\ref{prop:smallmean},
Theorem~\ref{thm:generalresolvent} and the analytic expansions
in Theorem~\ref{thm:localresponse}. There are finitely many components,
so one sufficiently small amplitude neighbourhood works for all of them.
\end{proof}

Together with the two-patch result, these findings suggest that
beginning observation with the lower local extinction coefficient might
always increase expected extinction time for sufficiently small positive amplitudes,
irrespective of initial occupancy. The following
counterexample shows that this is not the case.

\begin{proposition}\label{prop:mean10counterexample}
For $n=10$, $c=120$, $e=1$ and $\tau=1/32$, the response vector
satisfies
\[
 v_i>0\quad(1\le i\le9),\qquad
 -0.000131<v_{10}<-0.000130.
\]
\end{proposition}
\begin{proof}
Put $L=-K(1)$, $\boldsymbol z=-DL^{-1}\boldsymbol1$ and
$\boldsymbol y=L^{-1}\boldsymbol z$. Then
\[
 \boldsymbol v=(I+e^{-L/32})^{-1}(I-e^{-L/32})\boldsymbol y.
\]
The signs are established using exact rational arithmetic and a rigorous
remainder bound for a degree-$120$ Taylor approximation to the matrix
exponential. The calculation gives
\[
 \min_{1\le i\le9}v_i>0.35-10^{-22}>0,
 \qquad
 -0.000131<v_{10}<-0.000130.
\]
Appendix~\ref{app:n10certificate} gives the details of the verification.
\end{proof}
For sufficiently small positive amplitude, the mean lifetime therefore
decreases from state $10$ and increases from states $1,\ldots,9$,
whereas the asymptotic extinction rate increases.
\begin{remark}[Robustness of the counterexample]
For fixed $n$, the response vector depends analytically on the positive
parameters. The strict bounds in Proposition~\ref{prop:mean10counterexample}
therefore imply that the same sign pattern holds throughout an open
neighbourhood of $(c,e,\tau)=(120,1,1/32)$.
\end{remark}

\section{Discussion}

A longer expected extinction time can coexist with a faster long-time
decay of survival probability. Neither measure gives the wrong answer:
they retain different information about the same extinction-time
distribution. The opposing rankings rule out an ordering of the two
survival curves valid at all times. If the seasonal curve were everywhere
larger, it could not decay exponentially at a strictly faster rate;
if it were everywhere smaller, it could not have a larger integral.

The choice of persistence measure should follow the objective.
Expected extinction time describes the average remaining lifetime from
a specified initial occupancy and starting season, whereas the
asymptotic extinction rate describes the exponential tail independently
of those conditions. Neither determines survival probability at a
specified time. If the objective is to retain at least one occupied
patch over a particular planning horizon, the survival probability at
that horizon is the more direct quantity to examine. Either summary
measure alone may obscure differences in survival over the timescale
relevant to a conservation objective. In the homogeneous
model, the reciprocal decay rate is the intrinsic mean time to extinction
of Grimm and Wissel~\cite{GrimmWissel2004} and equals the expected
lifetime from the quasi-stationary distribution. In a periodic environment,
the long-time exponential decay may have a periodic prefactor, so the
reciprocal of the asymptotic extinction rate is an intrinsic timescale
but need not equal a mean lifetime from the periodic conditional regime
at a specified starting phase.

The distinction also matters in applied occupancy studies.
Moor et al.~\cite{Moor2024} distinguish local persistence, the
probability that an occupied pond remains occupied in the following
year, from incidence, an approximate long-term site-specific occupancy
probability derived from colonisation and persistence probabilities.
Neither quantity is the asymptotic extinction rate of the entire
metapopulation. The choice of persistence measure thus requires both a
temporal scale and a specification of the biological event being measured.

The different roles of phase are particularly revealing. Exchanging the
starting season reverses the first-order expected-extinction-time
response without changing the extinction rate. The ten-patch example
shows that, even when the phase is fixed, the initial occupancy can
determine whether seasonal variation is favourable or unfavourable as
measured by expected lifetime.

Environmental variation can change the overall pace of colonisation
and local extinction, or it can change their relative balance.
Corollary~\ref{cor:generalperiodicrate} distinguishes these effects:
proportional fluctuations merely change the clock of the process,
leaving the asymptotic extinction rate unchanged, whereas changes in the relative balance increase the asymptotic
extinction rate for sufficiently small nonzero amplitudes. For
sinusoidal profiles with fixed positive relative amplitudes and
frequency, the quadratic increase is greatest when high colonisation
coincides with low local extinction, and smallest when the profiles
are in phase. Although high colonisation and low local extinction
are individually favourable conditions, their seasonal coincidence
thus gives the largest reduction in persistence as measured by the
quadratic rate response. This comparison does not determine expected
extinction times or survival over particular time horizons.

For periodic colonisation alone, the sign of our finite-state rate
response is consistent with the qualitative prediction of
Baca\"er~\cite{Bacaer2015} for the large-population extinction timescale.
The asymptotic regimes are different: his small-amplitude approximation
to the large-population action has a term linear in the absolute
amplitude, whereas our fixed-$n$ rate response is quadratic.
Our result does not establish his conjectured large-population limit.

The model describes the metapopulation solely through its number of
occupied patches and does not represent patch heterogeneity, spatial
arrangement or structured dispersal. The extinction-rate sign theorem
allows both coefficients to vary; the expected-lifetime results concern
variation in local extinction alone, with constant colonisation and two
seasons of equal length. Each local comparison fixes the number of
patches, the baseline coefficients and the forcing profiles (including
their period) before taking the amplitude sufficiently small. No explicit
uniform amplitude neighbourhood or ordering at arbitrary amplitudes is
established outside the proportional-variation case.

An empirical application would require a defined patch network and an
observation model distinguishing local extinction from nondetection or
temporary absence. Dynamic occupancy analyses can account for imperfect
detection, as in Moor et al.~\cite{Moor2024}, and represent periodic
colonisation patterns through Fourier series~\cite{FidinoMagle2017}.
The fitted discrete-time probabilities cannot simply be substituted for
the continuous-time rates in our generator. Nor do seasonal observations
alone identify the counterfactual comparison with mean coefficients held
fixed. The present analysis isolates that comparison without attempting
empirical calibration.

The most immediate unresolved question concerns the expected-extinction-time
response. The cases $5\le n\le9$ are not resolved here. More generally,
it would be desirable to identify conditions on the coefficients, season
length and initial occupancy that determine its sign, and to extend the
analysis to unequal seasons and simultaneous variation in both
coefficients. The ten-patch example suggests examining whether negative
components of the response, when they occur, form a terminal interval
of initial occupancies; the example alone does not establish this.
Studying survival-curve crossings would also help connect the two
persistence measures to survival over specified time horizons.

Heterogeneous patches and structured dispersal would test which parts
of the logistic argument remain available when occupancy alone no
longer describes the system. Explicit amplitude bounds, including
estimates uniform in patch number or season length, would help connect
the local results to finite variations and large-system approximations.
The present results show why such comparisons must distinguish the
initial conditions and the aspect of survival that matters.

\section*{Data and code availability}

No empirical data were generated or analysed in this study. Python
scripts reproducing Figures~\ref{fig:seasonalresponse}
and~\ref{fig:frequencyresponse} accompany the manuscript. The Python
code accompanying Appendix B is provided as electronic supplementary
material and reproduces the exact rational calculations used to verify
the ten-patch counterexample. The verification uses SymPy and does not
rely on floating-point arithmetic.

\section*{Declaration of generative AI and AI-assisted
technologies in the manuscript preparation process}

The author used Microsoft Copilot and ChatGPT to assist with coding,
phrasing, exposition, checks of intermediate calculations, and review
and revision of the mathematical arguments. The author has reviewed and
edited the resulting material and takes full responsibility for the
content of the paper.

\appendix

\section{Expected-lifetime response for three and four patches}
\label{app:smallmean}

The following exact calculations support the componentwise positivity
used in Proposition~\ref{prop:smallmean}.

\begin{proof}[Proof of Proposition~\ref{prop:smallmean}]
Scale $L=e\widehat L$ and set $y=s/e^2$. The forcing vector is
$\boldsymbol z=e^{-1}\widehat{\boldsymbol z}$, where
$\widehat{\boldsymbol z}=-D\widehat L^{-1}\boldsymbol1$.
For $n=3$ put $x=2c/(3e)$; for $n=4$ put $x=c/(4e)$.
The corresponding matrices are
\[
 \widehat L_3=\begin{pmatrix}x+1&-x&0\\-2&x+2&-x\\0&-3&3\end{pmatrix},
 \qquad
 \widehat L_4=\begin{pmatrix}
 3x+1&-3x&0&0\\-2&4x+2&-4x&0\\
 0&-3&3x+3&-3x\\0&0&-4&4
 \end{pmatrix}.
\]
For $n=3$, direct multiplication gives
\begin{equation}
 (\widehat L_3^2+yI)^{-1}\widehat{\boldsymbol z}
 =\frac{y^2\widehat{\boldsymbol z}+y\boldsymbol a
              +36\widehat L_3^{-2}\widehat{\boldsymbol z}}
 {\det(\widehat L_3^2+yI)},
\end{equation}
where
\[
 \widehat{\boldsymbol z}=\begin{pmatrix}\frac{x^{2}}{6} + \frac{x}{2} + 1\\\frac{x}{3} + 1\\1\end{pmatrix},\qquad
 \boldsymbol a=\begin{pmatrix}\frac{x^{4}}{6} + \frac{19 x^{3}}{6} + \frac{67 x^{2}}{6} + \frac{43 x}{2} + 13\\x^{3} + \frac{22 x^{2}}{3} + \frac{67 x}{3} + 16\\2 x^{2} + 18 x + 14\end{pmatrix}.
\]
For $n=4$ the corresponding identity is
\begin{equation}
 (\widehat L_4^2+yI)^{-1}\widehat{\boldsymbol z}
 =\frac{y^3\widehat{\boldsymbol z}+y^2\boldsymbol a+y\boldsymbol b
              +576\widehat L_4^{-2}\widehat{\boldsymbol z}}
 {\det(\widehat L_4^2+yI)},
\end{equation}
with
\[
 \widehat{\boldsymbol z}=\begin{pmatrix}\frac{3 x^{3}}{2} + 2 x^{2} + \frac{3 x}{2} + 1\\x^{2} + \frac{4 x}{3} + 1\\\frac{3 x}{4} + 1\\1\end{pmatrix}.
\]
\[
 \boldsymbol a=\begin{pmatrix}\frac{75 x^{5}}{2} + 203 x^{4} + 285 x^{3} + 236 x^{2} + \frac{281 x}{2} + 29\\39 x^{4} + 148 x^{3} + 196 x^{2} + \frac{431 x}{3} + 32\\\frac{123 x^{3}}{4} + \frac{217 x^{2}}{2} + \frac{507 x}{4} + 30\\31 x^{2} + 105 x + 30\end{pmatrix}.
\]
\[
 \boldsymbol b=\begin{pmatrix}216 x^{7} + 1350 x^{6} + 5040 x^{5} + 7748 x^{4} + 7023 x^{3} + 4428 x^{2} + 1549 x + 244\\270 x^{6} + 2106 x^{5} + 4824 x^{4} + 5905 x^{3} + 4727 x^{2} + \frac{5671 x}{3} + 319\\594 x^{5} + 1890 x^{4} + 3465 x^{3} + 3901 x^{2} + 1758 x + 309\\270 x^{4} + 1395 x^{3} + 2901 x^{2} + 1485 x + 249\end{pmatrix}.
\]
These identities can be checked by multiplying through by
$\widehat L_n^2+yI$; the constants are
$(\det\widehat L_3)^2=36$ and $(\det\widehat L_4)^2=576$.
All displayed vector polynomials have strictly positive nonzero
coefficients. Also $\widehat L_n^{-1}>0$, since $-\widehat L_n$
is an irreducible transient subgenerator. Since $\widehat L_n$ is similar to a positive definite symmetric
matrix, its eigenvalues are positive, and hence
$\det(\widehat L_n^2+yI)>0$ for $y\ge 0$. Thus both resolvent vectors
are strictly positive for every $y\ge 0$.
The rescaling is explicitly
\[
 (L^2+sI)^{-1}\boldsymbol z
 =e^{-3}(\widehat L_n^2+(s/e^2)I)^{-1}
       \widehat{\boldsymbol z}>\boldsymbol0.
\]
Equation~\eqref{eq:meanfilter} proves the result.
\end{proof}

\section{Rigorous verification of the ten-patch counterexample}
\label{app:n10certificate}

\begin{proof}[Proof of Proposition~\ref{prop:mean10counterexample}]
The supplementary script reproduces the rational arithmetic used below.
Its filename is \nolinkurl{n10_exact_certificate_revised.py}. Put
\[
 L=-K(1),\qquad \boldsymbol z=-DL^{-1}\boldsymbol1,\qquad
 \boldsymbol y=L^{-1}\boldsymbol z,\qquad
 E=e^{-L/32}.
\]
Then the response formula~\eqref{eq:meanfilter} gives
\[
 \boldsymbol v=(I+E)^{-1}(I-E)\boldsymbol y.
\]
Set $C=-L/32$ and let
\[
 P_{120}=\sum_{k=0}^{120}\frac{C^k}{k!}.
\]
All entries of $L,D,\boldsymbol z,\boldsymbol y,C$ and $P_{120}$
are rational. We use the induced maximum row-sum norm. Exact
calculation gives
\[
 r:=\lVert C\rVert_\infty=\frac{305}{16}.
\]
Since $1000>r$,
\[
 e^r<\left(1-\frac r{1000}\right)^{-1000}.
\]
The Taylor remainder therefore satisfies
\[
 \lVert E-P_{120}\rVert_\infty
 \le e^r\frac{r^{121}}{121!}
 <\left(1-\frac r{1000}\right)^{-1000}
       \frac{r^{121}}{121!}
 <2.3\times10^{-38}.
\]
Denote the final rational upper bound by $\varepsilon$, and define
the rational vector
\[
 \boldsymbol w=(I+P_{120})^{-1}(I-P_{120})\boldsymbol y.
\]
Exact rational calculation gives
\[
 \lVert(I+P_{120})^{-1}\rVert_\infty<1.732,
 \qquad
 \lVert(I+P_{120})^{-1}\rVert_\infty\varepsilon<4\times10^{-38},
\]
and
\[
 \lVert\boldsymbol y+\boldsymbol w\rVert_\infty<21\times10^{14}.
\]
Write $\boldsymbol v=\boldsymbol w+\boldsymbol\delta$ and
$R=E-P_{120}$. The defining equations for $\boldsymbol v$ and
$\boldsymbol w$ give
\[
 (I+P_{120})\boldsymbol\delta
 =-R(\boldsymbol y+\boldsymbol w+\boldsymbol\delta).
\]
Consequently,
\[
 \lVert\boldsymbol\delta\rVert_\infty
 \le
 \frac{\lVert(I+P_{120})^{-1}\rVert_\infty\varepsilon}
 {1-\lVert(I+P_{120})^{-1}\rVert_\infty\varepsilon}
 \lVert\boldsymbol y+\boldsymbol w\rVert_\infty
 <\frac{(4\times10^{-38})(21\times10^{14})}
 {1-4\times10^{-38}}<10^{-22}.
\]
A final exact rational calculation gives
\[
 \min_{1\le i\le9}w_i=w_9>\frac{35}{100},
 \qquad
 -\frac{1308}{10^7}<w_{10}<-\frac{1307}{10^7}.
\]
It follows that
\[
 v_i>\frac{35}{100}-10^{-22}>0\quad(1\le i\le9),
\]
whereas
\[
 -\frac{131}{10^6}< -\frac{1308}{10^7}-10^{-22}
 <v_{10}< -\frac{1307}{10^7}+10^{-22}< -\frac{130}{10^6}.
\qedhere
\]
\end{proof}

\end{document}